\documentclass[11pt,letterpaper]{article}
\usepackage[utf8]{inputenc}
\usepackage{ dsfont }

\pdfoutput=1
\usepackage{color}
\definecolor{darkblue}{rgb}{0.1,0.1,.7}
\definecolor{darkred}{rgb}{0.7,0.1,.1}
\usepackage[colorlinks, linkcolor=red, citecolor=red, urlcolor=red, linktocpage]{hyperref}
\usepackage[]{amsmath}
\usepackage[]{graphicx}
\usepackage[]{latexsym}
\usepackage[utf8]{inputenc}
\usepackage{slashed,graphicx,color,amsmath,amssymb}
\usepackage[mathscr]{eucal}
\usepackage{mathrsfs}
\usepackage[margin=10pt,font=small,labelfont=bf]{caption}
\usepackage{amscd}
\usepackage{bm}
\usepackage{xcolor}
\usepackage{upgreek}
\usepackage[square, comma, sort&compress,numbers]{natbib}
\usepackage[all,cmtip]{xy}
\usepackage[margin=1.7in]{geometry}
\usepackage{cleveref}
\usepackage[color=cyan!30!white,linecolor=red,textsize=footnotesize]{todonotes}
\usepackage{soul}
\numberwithin{equation}{section}
\usepackage{framed} 
\definecolor{shadecolor}{rgb}{0.9,0.9,0.95}

\usepackage{graphicx,subcaption}

\usepackage{amsmath,amssymb,amsthm,mathtools,bm}
\usepackage{lmodern}
\usepackage[T1]{fontenc}
\usepackage{microtype}
\usepackage{graphicx}
\usepackage{adjustbox}
\usepackage{xcolor}
\usepackage{tikz}
\usetikzlibrary{positioning,arrows.meta,calc,decorations.pathmorphing,decorations.markings,patterns,shapes.misc}
\usepackage{pgfplots}
\pgfplotsset{compat=1.17}
\usepackage{enumitem}
\usepackage{caption}
\theoremstyle{remark}

\newcommand{\N}{N}
\newcommand{\gs}{g_s}
\newcommand{\lam}{\lambda}

\newcommand{\dd}{\mathrm{d}}
\newcommand{\ii}{\mathrm{i}}
\newcommand{\ee}{\mathrm{e}}

\newcommand{\cO}{\mathcal{O}}

\newcommand{\bb}{\bar\beta}
\newcommand{\gb}{\bar\gamma}
\newcommand{\pb}{\bar\partial}

\newcommand{\CLD}{\mathrm{CLD}}

\newcommand{\kap}{\kappa}
\newcommand{\rc}{r_{\rm c}}

\usepackage[utf8]{inputenc}
\usepackage{tikz}
\usetikzlibrary{shapes.misc}
\usetikzlibrary{decorations.markings}
\tikzset{cross/.style={cross out, draw=black, ultra thick, minimum size=2*(#1-\pgflinewidth), inner sep=0pt, outer sep=0pt},
cross/.default={5pt}}
\usetikzlibrary{decorations.pathmorphing}

\tikzset{snake it/.style={decorate, decoration=snake}}

\usetikzlibrary{arrows}
\usetikzlibrary{decorations.markings}
\tikzset{
  big arrow/.style={
    decoration={markings,mark=at position 1 with {\arrow[scale=2.5,#1]{>}}},
    postaction={decorate},
    shorten >=0.4pt},
  big arrow/.default=blue}
  \tikzset{
  double arrow/.style={
    decoration={markings,mark=at position 1 with {\arrow[scale=2.5,#1]{>>}}},
    postaction={decorate},
    shorten >=0.4pt},
  big arrow/.default=blue}
  
\usetikzlibrary{calc} 

 \makeatletter
 \g@addto@macro\bfseries{\boldmath}
 \makeatother

\makeatletter
\if@todonotes@disabled

\else

\fi
\makeatother

\begin{document}

\definecolor{tinge}{RGB}{255, 244, 195}
\sethlcolor{tinge}
\setstcolor{red}

\vspace{.2in} {\Large
\begin{center}
{\LARGE Instantons in Two-dimensional Yang–Mills from D1-Branes in \\ Dual String Theory} 
\end{center}}
\vspace{.2in}
\begin{center}
{Pronobesh Maity}
\\
\vspace{.3in}
\small{
\textit{ Department of Physics, North Carolina State University, Raleigh, NC 27695, USA.}
} 


\vspace{0.5cm}

{\tt  pmaity$\otimes$ncsu.edu}



\end{center}

\vspace{.5in}

\begin{abstract}
\normalsize


Recently, a bosonic string dual to chiral two-dimensional Yang--Mills at large $N_c$ and finite ’t Hooft coupling has been put forward as a non-critical generalization of non-relativistic string theory. We propose that the flux-carrying Euclidean D1-branes that wrap the target torus in this string theory describe the instanton sectors of two-dimensional Yang--Mills. Using a target space regularization, the renormalized disc partition function reproduces the quadratic flux dependence of the instanton action with no Born--Infeld correction, while the disc one-point function exhibits the expected holonomy phase. These results provide evidence for a non-perturbative extension of the duality.


\end{abstract}

\vskip 1cm \hspace{0.7cm}
\thispagestyle{empty}
\newpage

\noindent\rule{\textwidth}{.1pt}\vspace{-1.2cm}
\begingroup
\hypersetup{linkcolor=black}
\tableofcontents
\endgroup
\noindent\rule{\textwidth}{.2pt}

\section{Introduction}

One of the most compelling prospects for connecting string theory
to the natural world arises from the physics of confinement. The
colour-electric flux tube stretched between a quark and
antiquark in quantum chromodynamics (QCD) behaves in many respects
like a string. Whether such flux tubes can be identified with the
fundamental strings of a dual description, thereby leading to a
string formulation of four-dimensional non-supersymmetric QCD,
remains a long-standing challenge in theoretical physics.

Two-dimensional Yang--Mills theory provides a tractable laboratory
for exploring this broader question~\cite{GT93}. In this spirit, a bosonic worldsheet theory dual to its chiral sector at large $N_c$ and finite 't~Hooft coupling was recently proposed
in~\cite{Komatsu-Maity1,Komatsu-Maity2}. This theory is a noncritical
generalization of the nonrelativistic string theory of Gomis and
Ooguri~\cite{GO00}. Its construction raises a natural question.
Does the proposed duality extend beyond the perturbative $1/N_c$
expansion, and can its worldsheet path integral reproduce effects
in the gauge theory that are exponentially small in $N_c$?

Such effects can profoundly influence the large-$N_c$ dynamics.
A striking example is the Douglas--Kazakov transition on the sphere
~\cite{Douglas:1993iia}, where instantons that are exponentially
suppressed at small area proliferate at the critical
area~\cite{GM94}. The exact solvability of two-dimensional
Yang--Mills theory, together with the explicit description of its
instanton sectors~\cite{Witten1992,GM94,Griguolo:1998kq}, makes it
particularly well suited to testing gauge/string duality beyond
the perturbative $1/N_c$ expansion.

In this paper, we take a first step towards a nonperturbative
completion of such duality by identifying the D-brane associated
with the simplest instanton on a target torus. As in the matrix
models of noncritical strings~\cite{David1991}, this
instanton involves a single eigenvalue, here an eigenvalue of the
spatial holonomy.


To make this correspondence precise, consider two-dimensional $U(N_c)$ Yang--Mills theory at large $N_c$ on a Euclidean torus of spatial circumference $L$ and Euclidean time period $L_E$. At each time $\tau$, the gauge-invariant configuration is specified by the conjugacy class of the spatial holonomy, or equivalently by its unordered set of eigenvalues,
\[
U(\tau)=\mathcal P\exp\!\left(i\oint_{S^1_x} A_x\,dx\right),
\qquad \operatorname{spec}U(\tau)=\{e^{i\theta_1(\tau)},\ldots,e^{i\theta_{N_c}(\tau)}\}\, .
\]
These angles are the positions of the particles in the free-fermion description of two-dimensional Yang–Mills~\cite{MP93,BCDP98}. Now we follow one \textit{eigenangle}. Since only \(e^{i\theta_1}\) has to return to its initial value, the angle itself can advance by \(2\pi m\) (Fig.~\ref{fig:worldlines}). The classical trajectory makes this rotation at constant speed,
\begin{equation}\label{theta_1}
    \theta_1(\tau)=\theta_1(0)+\frac{2\pi m}{L_E}\tau\, .
\end{equation}
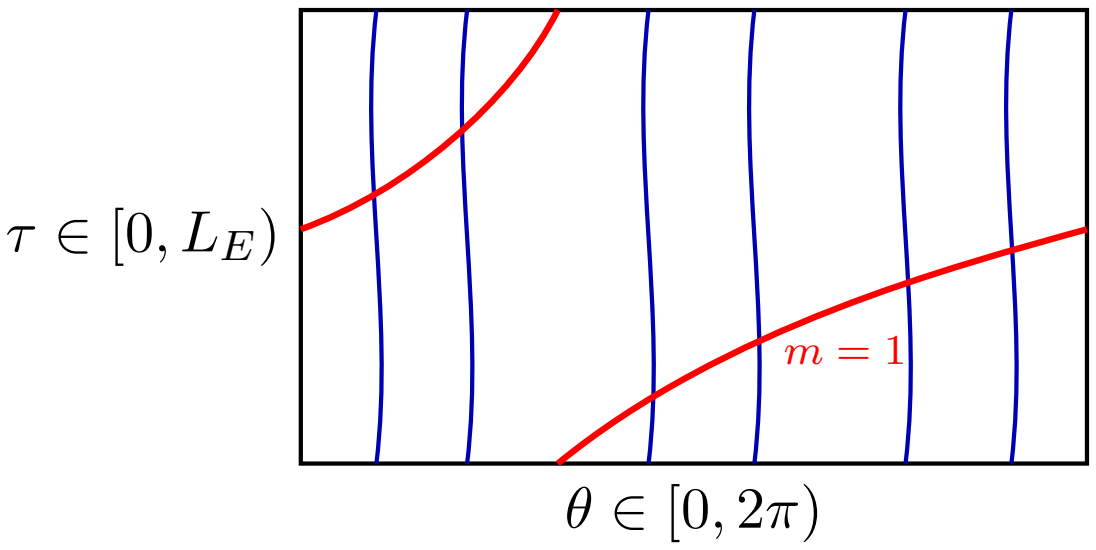
\begin{figure}[!htb]
\hspace{+4cm}
\begin{tikzpicture}[scale=1]
\draw[thick] (0,0) rectangle (5.2,3);
\node[below] at (2.6,0) {$\theta\in[0,2\pi)$};
\node[left, align=center] at (0,1.5) {$\tau\in[0,L_E)$};
\foreach \x in {0.5,1.1,2.3,3.0,4.0,4.7} \draw[blue!70!black, thick] (\x,0) .. controls (\x+0.12,1) and (\x-0.12,2) .. (\x,3);
\draw[red, very thick] (1.7,0) .. controls (2.8,0.9) and (4.3,1.3) .. (5.2,1.55);
\draw[red, very thick] (0,1.55) .. controls (0.7,1.8) and (1.4,2.4) .. (1.7,3);
\node[red] at (3.6,0.75) {\scriptsize $m=1$};
\end{tikzpicture}
\caption{The eigenangles of the spatial holonomy on the Euclidean torus as a gas of free-fermion worldlines. The blue eigenangles return to their initial values after the Euclidean period $L_E$, whereas the red one winds once around the unit circle, as in the eigenvalue instanton \eqref{theta_1} with $m=1$. Its action \eqref{action_eigenvalue_instanton} is that of a free particle whose mass is proportional to $N_c$, and hence to the inverse string
coupling \eqref{eq:dictionary}, as expected of a D-brane. The worldlines are drawn as generic paths of the Euclidean path integral, which differ from the straight classical trajectories in \eqref{theta_1} by periodic fluctuations.}
\label{fig:worldlines}
\end{figure}
To see what this means for the gauge field, we choose \(A_\tau=0\) on the time interval and take \((A_x)_{11}=\theta_1(\tau)/L\). Then the field strength and its flux through the torus reads
\begin{equation}
    (F_{\tau x})_{11}=\frac{\dot\theta_1}{L}=\frac{2\pi m}{A},
\qquad
\frac{1}{2\pi}\int_{T^2}F^{(1)}=m \, ,
\end{equation}
where $A$ is the area of the target torus. Thus the winding of the eigenangle is the first Chern number of the corresponding colour line bundle. The instanton is spread uniformly over the torus. Its elementary mechanical analogue is a free rotor making \(m\) turns in a prescribed Euclidean time~\cite{Griguolo:1998kq}. With the other eigenangles stationary, the classical
contribution of this \textit{eigenvalue instanton} to the Euclidean action is
\begin{equation}\label{action_eigenvalue_instanton}
    S_m
=\frac{1}{2g_{\rm YM}^2L}\int_0^{L_E}d\tau\,\dot\theta_1^{\,2}
=\frac{2\pi^2N_c m^2}{\lambda A} \, .
\end{equation}
These constant-curvature connections belong to the critical sets of the Yang--Mills functional classified by Atiyah and Bott~\cite{AB83}, and Witten related the quantum path integral to a sum over these critical
sets~\cite{Witten1992}.

We propose that a D1-brane wrapping the target torus supplies this flux saddle in a nonperturbative completion of the worldsheet dual to chiral 2D YM proposed in \cite{Komatsu-Maity1, Komatsu-Maity2}. The motivation is as follows. A closed string that wraps the spatial circle $w$ times is
represented in the gauge theory by~\cite{MP93}
\begin{equation}
 \operatorname{tr} \,[U(\tau)^w]=\sum_{j=1}^{N_c}e^{iw\theta_j(\tau)} \, .
 \label{eq:intro-winding-trace}
\end{equation}
Now let $e^{i\vartheta(\tau)}$ be the spatial Wilson line of a wrapped D1-brane\footnote{The wrapped D1-brane also has a counterpart among the D-branes of nonrelativistic string theory~\cite{GYY20}. There, the open strings on a brane transverse to the longitudinal spatial direction are nonrelativistic and are described at low energies by a Galilean-invariant Yang--Mills theory.}. With the insertion of a closed string vertex operator for a state of winding $w$, the boundary of the worldsheet disc also winds $w$ times, and its Wilson factor at time $\tau$ is therefore $e^{iw\vartheta(\tau)}$~\cite{Elitzur:1998va}. For every $w$, this is the phase of one summand in \eqref{eq:intro-winding-trace}. When the brane carries $m$ units of uniform worldvolume flux, its Wilson angle advances by $2\pi m$ in one Euclidean period, thus reproducing
\eqref{theta_1}. An analogous identification of an individual matrix eigenvalue with a D-brane occurs in the $c=1$ string theory~\cite{McGreevyVerlinde2003,KlebanovMaldacenaSeiberg2003}. 


 We test the proposal with two disc amplitudes on the D1-brane carrying $m$ units of flux. Both are computed directly from the worldsheet path integral, which localizes on holomorphic maps with free boundary values. Regulated with a target-space cutoff similar to that of \cite{Komatsu-Maity2}, the disc partition function becomes finite after renormalization of the brane tension and the $\theta$-angle. The result \eqref{final_partition} is quadratic in the flux and reproduces\footnote{The flux saddles belong equally to the chiral sector. At finite $N_c$ the chiral condition bounds the momenta of the free fermions from below, at the lower edge of the Fermi sea~\cite{Douglas:1993wy}, and the weight $e^{-S_m}$ relative to the saddle without flux remains unchanged, up to terms of relative order
$e^{-N_c\lambda A/8}$.} the instanton action \eqref{action_eigenvalue_instanton}
up to the overall disc normalization, with no Born--Infeld corrections. Notably, this quadratic term is finite and nonvanishing precisely when the conformal anomaly of the worldsheet theory cancels (see footnote~\ref{footnote_3}). For the disc one-point function of the winding-$w$ vertex operator, the straight boundary curve at fixed Euclidean time $\tau$ is a stable saddle. Up to an overall coefficient, the amplitude \eqref{final_one-point} has the position dependence of a primary of weights $(1,1)$ and carries the phase $e^{iw\vartheta(\tau)}$ anticipated above.

The paper is organized as follows. In section~\ref{sec:worldsheet-dual}, we review the worldsheet theory of \cite{Komatsu-Maity1,Komatsu-Maity2} and introduce the wrapped D1-brane, whose worldvolume flux enters as an imaginary shift of the string tension. In section~\ref{Boundary_conditions}, we derive the boundary conditions on the brane and show that they are classically conformal. Sections~\ref{Disc_partition_function} and~\ref{Disc_one_point_function} are devoted to the disc partition function and the disc one-point function, respectively. We conclude in section~\ref{sec:conclusion} with a discussion of open problems. Appendix~\ref{folded_maps} treats the branched disc maps set
aside in section~\ref{Disc_partition_function}.

\section{Worldsheet dual to chiral two-dimensional Yang--Mills}
\label{sec:worldsheet-dual}
In this section, we review the worldsheet theory proposed in \cite{Komatsu-Maity1,Komatsu-Maity2} as the closed string dual of chiral two-dimensional Yang--Mills. We recall its action, the vertex operators of the winding strings, and the target space regularization that defines the renormalized string coupling of the dictionary \eqref{eq:dictionary}. We then introduce the Euclidean D1-brane wrapping the target torus and show that its worldvolume flux enters the worldsheet action through an imaginary shift \eqref{eq:km-disc-kappa} of the coefficient of the tension term.

We consider $U(N_c)$ Yang--Mills theory at large-$N_c$ and fixed 't Hooft coupling, $\lambda=g_{\mathrm{YM}}^2N_c$. On a spatial circle of circumference $2\pi R$, a gauge-invariant state is a class function of the holonomy $U$ around the circle. The chiral sector of the theory has a basis of states which are products of $\operatorname{tr}U^w$ with $w>0$. A single trace represents a closed string winding $w$ times around the circle, and the Hamiltonian of the chiral Yang--Mills describes the propagation and joining and splitting of these winding strings. The proposal of Refs.~\cite{Komatsu-Maity1,Komatsu-Maity2} gives an explicit worldsheet description of this on flat targets at finite $\lambda$.

Let $\gamma=X^1+X^0$ and $\bar\gamma=X^1-X^0$ be the target-space
light-cone coordinates. In conformal gauge, the action on a worldsheet
$\Sigma$ with boundary is
\begin{align}
 S={}&\int_\Sigma\frac{\mathrm{d}^2z}{2\pi}
 \bigg[\beta\bar\partial\gamma+\bar\beta\partial\bar\gamma
 +\kappa\big(\partial\gamma\,\bar\partial\bar\gamma
             -\bar\partial\gamma\,\partial\bar\gamma\big)
 \nonumber\\[-2pt]
 &\hspace{3em}
 +\frac{q}{2}\big(2\partial\varphi\,\bar\partial\varphi
                    +\hat R\,\varphi\big)\bigg]
 +\frac{q}{\pi}\int_{\partial\Sigma}\mathrm{d}s\,\hat k\,\varphi
 +S_{\text{bc ghost}}\,,
 \quad\text{with}\quad
 \varphi=\log\!\left(
 \frac{\partial\gamma\,\bar\partial\bar\gamma}{R^2}\right).
 \label{eq:KMaction}
\end{align}
Here $\hat R$ is the Ricci scalar of the fiducial worldsheet metric, and
$\hat k$ is the geodesic curvature along its boundary. The contribution of chiral composite linear dilaton (CLD) field, $\varphi$ shifts the matter central charge from $2$ to $2+24q$, so the cancellation against the ghosts requires $q=1$ for the absence of any conformal anomaly \cite{Komatsu-Maity1, Komatsu:2025onf} (see footnote \ref{footnote_3} for another consistency with our analysis). In the closed string analysis of \cite{Komatsu-Maity1, Komatsu-Maity2}, $\kappa$ represents the string tension, $\kappa_\lambda=\lambda\pi/2$. 
The matter vertex for a string of winding $w$ and energy $E_w$ is
\begin{equation}
 \mathcal V_w(z,\bar z)=
 \exp\!\left[\mathrm{i}wR\int^{(z,\bar z)}
        \big(\beta\,\mathrm{d}z'-\bar\beta\,\mathrm{d}\bar z'\big)\right]
 \exp\!\left[-\mathrm{i}E_w X^0(z,\bar z)\right],
 \qquad E_w=\pi\lambda Rw .
 \label{eq:km-winding-vertex}
\end{equation}
The line integral imposes the monodromy $X^1\mapsto (X^1+2\pi Rw)$ around the puncture created by the vertex operator insertion on the worldsheet. In the prescription for string
amplitudes, the renormalized on-shell matter vertices transform as
primaries of weights $(q,q)$ as was demonstrated in \cite{Komatsu-Maity1, Komatsu-Maity2} by showing the
three-point worldsheet correlator proportional to $|z_{12}z_{23}z_{31}|^{-2q}$,
where $z_{ij}=z_i-z_j$. 
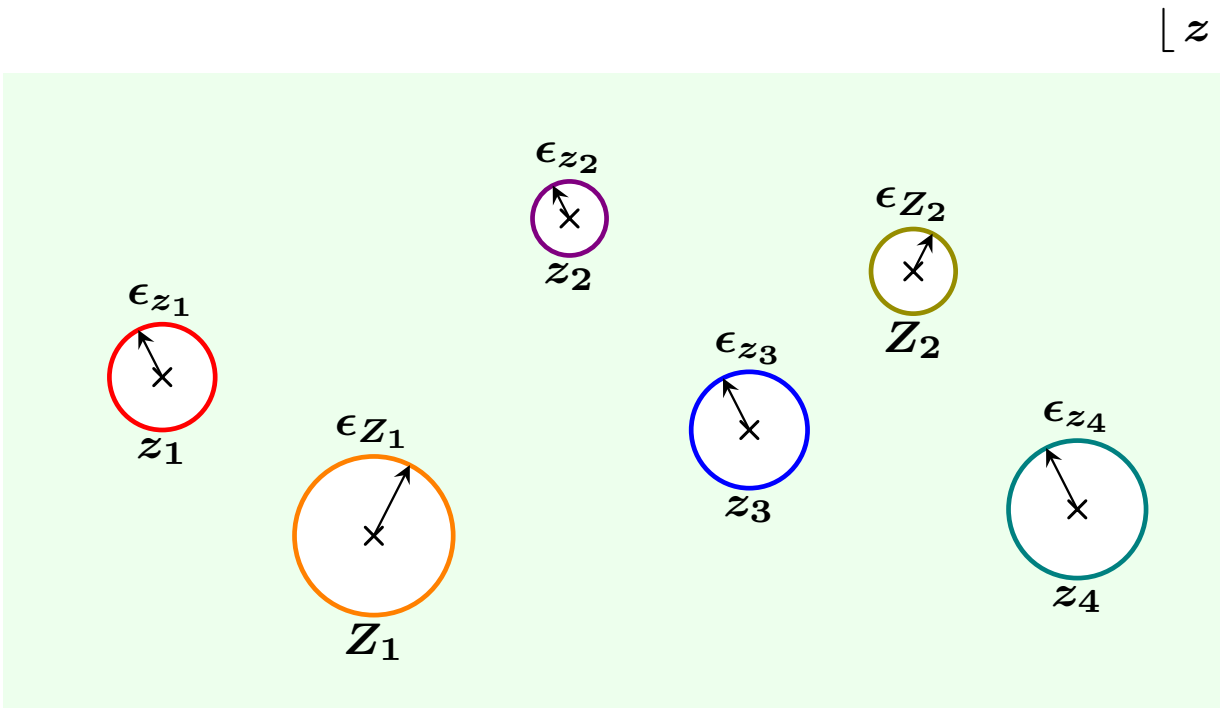
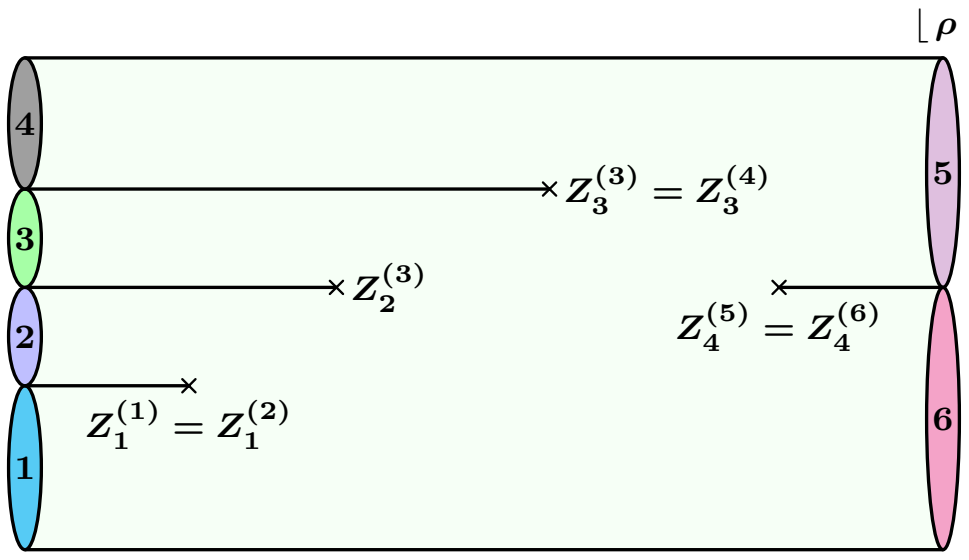
\begin{figure}[!htb]
  \centering
  \tikzset{
    ws edge/.style={draw=black,line width=0.78pt},
    ws cross/.pic={\draw[black,line width=0.55pt,line cap=round]
      (-1.55pt,-1.55pt) -- (1.55pt,1.55pt)
      (-1.55pt,1.55pt) -- (1.55pt,-1.55pt);}
  }

  \begin{subfigure}[b]{0.400\linewidth}
    \centering
    \resizebox{\linewidth}{!}{%
      \begin{tikzpicture}[x=2.7mm,y=2.7mm,font=\scriptsize,
                          line cap=round,line join=round]
        \path[use as bounding box] (-1.8,-8.8) rectangle (28.8,10.3);
        \fill[green!3.5] (0,-6.5) rectangle (28,8.5);

        \foreach \px/\py/\ry/\col/\leg in {
          0/-4/2.5/cyan!55/1, 0/0/1.5/blue!25/2,
          0/3/1.5/green!35/3, 0/6.5/2/gray!75/4,
          28/5/3.5/violet!25/5, 28/-2.5/4/magenta!45/6}{
          \draw[ws edge,fill=\col] (\px,\py) ellipse (0.5 and \ry);
          \node[inner sep=0pt,font=\scriptsize\bfseries] at (\px,\py) {\leg};
        }
        \draw[ws edge] (0,-6.5) -- (28,-6.5)
                       (0, 8.5) -- (28, 8.5)
                       (0,-1.5) -- (5,-1.5)
                       (0, 1.5) -- (9.5,1.5)
                       (0, 4.5) -- (16,4.5)
                       (23,1.5) -- (28,1.5);

        \foreach \pt in {(5,-1.5),(9.5,1.5),(16,4.5),(23,1.5)}
          \pic at \pt {ws cross};

        \node[below=2.1pt,inner sep=1pt] at (5,-1.5)
          {$\boldsymbol{Z_1^{(1)}=Z_1^{(2)}}$};
        \node[right=2.1pt,inner sep=1pt] at (9.5,1.5)
          {$\boldsymbol{Z_2^{(3)}}$};
        \node[right=2.1pt,inner sep=1pt] at (16,4.5)
          {$\boldsymbol{Z_3^{(3)}=Z_3^{(4)}}$};
        \node[below=2.1pt,inner sep=1pt] at (23,1.5)
          {$\boldsymbol{Z_4^{(5)}=Z_4^{(6)}}$};
        \node[anchor=south east,inner sep=0pt] at (28.45,8.95)
          {$\lfloor\,\boldsymbol{\rho}$};
      \end{tikzpicture}%
    }
    \caption{Six-point closed string tree diagram in the $\rho$-plane.}
    \label{Light_cone_string_diagram}
  \end{subfigure}\hfill%
  \begin{subfigure}[b]{0.485\linewidth}
    \centering
    \resizebox{\linewidth}{!}{%
      \begin{tikzpicture}[x=3.36mm,y=3.36mm,font=\scriptsize,
                          line cap=round,line join=round]
        \path[use as bounding box] (0,-1.55) rectangle (23,12.35);
        \fill[green!7] (0,-1.25) rectangle (23,10.75);

        \foreach \pt/\px/\py/\rad/\col/\ang in {
          z_1/3/5/1/red/117,       Z_1/7/2/1.5/orange/63,
          z_2/10.7/8/0.7/violet/117, z_3/14.1/4/1.1/blue/117,
          Z_2/17.2/7/0.8/olive/63,  z_4/20.3/2.5/1.3/teal/117}{
          \draw[draw=\col,fill=white,line width=0.85pt]
            (\px,\py) circle (\rad);
          \draw[->,>=stealth,line width=0.42pt]
            (\px,\py) -- ++(\ang:\rad);
          \pic at (\px,\py) {ws cross};
          \node[anchor=north,inner sep=1.3pt] at (\px,{\py-\rad})
            {$\boldsymbol{\pt}$};
          \node[anchor=south,inner sep=1.3pt] at (\px,{\py+\rad})
            {$\boldsymbol{\epsilon_{\pt}}$};
        }
        \node[anchor=south east,inner sep=0pt] at (22.85,11.12)
          {$\lfloor\,\boldsymbol{z}$};
      \end{tikzpicture}%
    }
    \caption{Excision discs in the $z$-plane.}
    \label{excising_discs}
  \end{subfigure}
  \caption{In the six-point closed-string tree diagram (left),
\(Z_I^{(k)}\) labels the interaction point at which the \(k\)-th
external string joins or splits. The four-point example (right) shows the worldsheet discs excised around the vertex insertions \(z_k\) and the interaction points \(Z_I\) to regulate the CLD action evaluated on the Mandelstam map~\eqref{eq:km-mandelstam-map}. The excision at infinity lies outside the patch shown. At each \(Z_I\), we fix the size of the excised disc's image in target space and absorb the resulting cutoff dependence into the renormalization of the string coupling. Both panels are reproduced from~\cite{Komatsu-Maity2}.}
\label{fig:worldsheet-panels}
\end{figure}

On the sphere with winding vertex insertions, we can integrate out $\beta, \bar{\beta}$ which localizes $(\gamma,\bar{\gamma})$ to the Mandelstam maps \cite{Mandelstam:1985ww}, 
\begin{equation}
 \gamma(z)=x^++R\rho(z),\qquad
 \rho(z)=-\mathrm{i}\sum_{j=1}^{n}w_j\log(z-z_j),\qquad
 \sum_{j=1}^{n}w_j=0 .
 \label{eq:km-mandelstam-map}
\end{equation}
One can show that the tension term of the worldsheet action cancel against the energy dependence of the vertex operators at the Mandelstam maps. The string tree diagram is thus computed by the CLD action localized at these maps. We note that the meromorphic differential $\mathrm{d}\rho$ has simple poles at the
punctures and, generically, $(n-2)$ simple zeros $Z_I$  which are called the ``interaction'' points (Fig.~\ref{fig:worldsheet-panels}). Near such a zero, $\rho(z)-\rho(Z_I)\simeq\tfrac12\rho''(Z_I)(z-Z_I)^2$. Thus two sheets meet there, giving the worldsheet description of string joining and splitting. Since $\varphi\simeq\log|z-Z_I|^2$ near $z=Z_I$, its kinetic term in the CLD action has a logarithmic
divergence. To regulate this, at each interaction point we excise a neighbourhood of fixed target-space radius $Rr$, defined by $|\rho(z)-\rho(Z_I)|=r$. 
The $(n-2)$ such factors in a sphere amplitude combine with $g_s^{\,n-2}$ to give the renormalized string coupling $\boldsymbol{g}_s=(2r)^q g_s$. Another source of divergence of the CLD action come from the external punctures $\{z_j\}$, where we use worldsheet cutoff $|z-z_j|=\epsilon_j$
and absorb their dependence into the normalization of the vertex operators \eqref{eq:km-winding-vertex}. 

These regularisation prescriptions allow us to evaluate the two- and three-point string amplitudes explicitly. Matching them to the corresponding amplitudes for winding states in chiral Yang--Mills
theory gives the dictionary for the duality:
\begin{equation}
 \boldsymbol{g}_s=\frac{\lambda r R^2}{2N_c}\,,
 \label{eq:dictionary}
\end{equation}
where $r$ parametrizes the scaling ambiguity in the  normalization of the winding states. Further checks of the duality include the genus-one free energy
for a toroidal target, the factorisation of the four-string amplitude at its poles, and the area law for a contractible Wilson loop~\cite{Komatsu-Maity1,Komatsu-Maity2}.

In our context, we take the target to be a Euclidean torus, with $\gamma=X^1+\mathrm{i}X^0_E$ and $\bar\gamma=X^1-\mathrm{i}X^0_E$, and consider a D1-brane wrapping the torus.
An open-string endpoint has unit charge under the brane's $U(1)$ gauge field, so the disc boundary contributes the Wilson phase
$\exp(\mathrm{i}\oint_{\partial D}X^*\mathcal A)$. In the sector with flux $m\in\mathbb Z$, a convenient choice of the gauge potential and its field strength are
\begin{equation}
 \mathcal A=\frac{\pi m}{A}
 \big(X^0_E\,\mathrm{d}X^1-X^1\,\mathrm{d}X^0_E\big),\qquad
 F=\mathrm{d}\mathcal A=\frac{2\pi m}{A}\,
                  \mathrm{d}X^0_E\wedge\mathrm{d}X^1 .
 \label{eq:km-d1-flux}
\end{equation}
The potential is periodic up to gauge transformations, and $m$ is the
first Chern number with the torus target oriented by
$\mathrm{d}X^0_E\wedge\mathrm{d}X^1$. Using
$\mathrm{d}X^0_E\wedge\mathrm{d}X^1=-(\mathrm{i}/2)\,\mathrm{d}\gamma
\wedge\mathrm{d}\bar\gamma$ and $\mathrm{d}^2z=\mathrm{i}\,\mathrm{d}z
\wedge\mathrm{d}\bar z$, for an unpunctured disc, we obtain the flux contribution to the Euclidean worldsheet action,
\begin{align}
 S_{\rm flux}
 &=-\mathrm{i}\oint_{\partial D}X^*\mathcal A
  =-\mathrm{i}\int_D X^*F
 \nonumber=\frac{\mathrm{i}\pi m}{A}\int_D\mathrm{d}^2z\,
 \big(\partial\gamma\,\bar\partial\bar\gamma
      -\bar\partial\gamma\,\partial\bar\gamma\big) \, .
 \label{eq:km-disc-flux-action}
\end{align}
The flux couples to the same oriented area as the bulk tension term.
Its effect on the disc is therefore incorporated in
\eqref{eq:KMaction} by setting
\begin{equation}
 \kappa=\kappa_\lambda+\frac{2\pi^2\mathrm{i}m}{A}
        =\frac{ \lambda\pi}{2}+\frac{2\pi^2\mathrm{i}m}{A} \, .
 \label{eq:km-disc-kappa}
\end{equation}
Since ${\rm Re}\,\kappa=\kappa_\lambda>0$, the flux changes the weight of a map only by a phase.

\section{Boundary conditions on the D1-brane}\label{Boundary_conditions}
In this section, we derive the boundary conditions obeyed by the worldsheet fields on the wrapped D1-brane. Since the brane fills the two-dimensional target, the endpoints of the open string are free to move in both target directions, and the boundary values of $\gamma$ and $\gb$ are left unconstrained. We also show that the resulting conditions \eqref{eq:D1bc} preserve conformal invariance at the classical level. The analogous boundary conditions on the D0-brane have been analyzed in \cite{Komatsu:2025onf}.

On the upper half plane (UHP), we set the complex coordinates, $z=x^1+\ii x^2$, $x^2\ge0$ with boundary at $x^2=0$. We take the measure to be $\dd^2z=2\dd x^1\dd x^2$. The divergence theorem in these coordinates for any vector with components $(f_z,f_{\bar z})$ reads
\begin{equation}
 \int_{\rm UHP}\dd^2z\,\big(\partial_z f_{\bar z}+\partial_{\bar z}f_z\big)=\ii\int_{\partial\Sigma}\dd x^1\,\big(f_{\bar z}-f_z\big)\Big|_{x^2=0}\,,
 \label{eq:divthm}
\end{equation}
On the boundary, $\partial_1\gamma=\partial\gamma$ and $\partial_1\gb=\pb\gb$. First we vary the $\gamma,\gb$ of the $\beta$-$\gamma$ part of the action \eqref{eq:KMaction}:
\begin{equation}
\begin{split}
\delta S_{\beta\gamma}\Big|_{\partial} =\int\frac{\dd^2z}{2\pi}\big[\pb(\beta\,\delta\gamma)+\partial(\bb\,\delta\gb)\big]-\int\frac{\dd^2z}{2\pi}\big[(\pb\beta)\delta\gamma+(\partial\bb)\delta\gb\big] = \frac{i}{2\pi} \int_{\partial\Sigma} dx^1 (\bar{\beta} \delta\bar{\gamma} - \beta \delta \gamma )\, ,
\end{split}
\end{equation}
where we have used the bulk equations, $\pb\beta=0=\partial\bb$ away from sources, and applied  \eqref{eq:divthm} with $f_z=\beta\delta\gamma$, $f_{\bar z}=\bb\delta\gb$. For the variation of the tensionful term, it is convenient to write it as a boundary integral and then take its variation with respect to $\gamma, \bar{\gamma}$: 
\begin{equation}
 S_\kappa=\frac{\ii\kappa}{4\pi} \int_{\partial \Sigma}\big(\gamma\,d\gb-\gb\,d\gamma\big)\, ,\quad \delta S_\kappa\Big|_\partial=\frac{\ii\kap}{2\pi}\int_{\partial\Sigma}\dd x^1\big(\delta\gamma\,\bar{\partial} \gb-\delta\gb\,\partial\gamma\big)\,.
 \label{eq:lamStokes}
\end{equation}
Next we turn to the CLD kinetic term, $\frac q2\int\frac{\dd^2z}{2\pi}\,2\partial\varphi\pb\varphi=\frac{q}{4\pi}\int\dd^2x\,\partial_a\varphi\partial^a\varphi$. Its variation with respect to dilaton field $\varphi$ gives
\begin{equation}
 \delta\Big(\frac{q}{4\pi}\int\dd^2x\,(\partial\varphi)^2\Big)=\frac{q}{2\pi}\int_{\partial\Sigma}\dd x^1\,\delta\varphi\,\partial_n\varphi-\frac{q}{2\pi}\int\dd^2x\,\delta\varphi\,\nabla^2\varphi\,,
 \label{eq:CLDvar}
\end{equation}
where the bulk term vanishes on shell since $\varphi$ is harmonic away from sources. On a general surface, the variation of the curvature terms of the CLD action is $\frac{q}{2\pi}\int_\Sigma\sqrt g\hat R\,\delta\varphi+\frac q\pi\int_{\partial\Sigma} \hat{k}\,\delta\varphi\,\dd s$. In conformal gauge on the flat UHP, both terms vanish. On the boundary the geodesic curvature adds $2\hat{k}$ to $\partial_n\varphi$ in the kinetic term \eqref{eq:CLDvar}, so that the full boundary variation of the CLD action is
\begin{align}
     \delta S_{\CLD}\big|_\partial= \frac{q}{2\pi}\int_{\partial\Sigma}\dd x^1\,\delta\varphi\,(\partial_n\varphi+2\hat{k}) \, .
\end{align}
Now the subtlety lies in the fact that $\varphi$ is composite, so $\delta\varphi$ contains derivatives of the variations of the map:
\begin{equation}
 \delta\varphi=\frac{\partial(\delta\gamma)}{\partial\gamma}+\frac{\pb(\delta\gb)}{\pb\gb}
 =\frac{\partial_1\delta\gamma-\ii\,\partial_2\delta\gamma}{2\,\partial\gamma}+\frac{\partial_1\delta\gb+\ii\,\partial_2\delta\gb}{2\,\pb\gb}\,.
 \label{eq:deltaphi}
\end{equation}
The tangential derivatives $\partial_1\delta\gamma$ can be integrated by parts along the boundary, but the normal derivatives $\partial_2\delta\gamma$ cannot, since for an action with two derivatives of $\varphi$, i.e.\ three of $\gamma$, the normal derivative of $\delta\gamma$ at the boundary is independent boundary data. Inserting \eqref{eq:deltaphi} in \eqref{eq:CLDvar} and integrating the $\partial_1$ terms by parts, we obtain
\begin{equation}
 \delta S_{\CLD}\big|_\partial=\frac{q}{4\pi}\int_{\partial\Sigma}\dd x^1\Big[-\delta\gamma\,\partial_1\Big(\frac{\partial_n\varphi+2\hat{k}}{\partial\gamma}\Big)-\ii\,\partial_2\delta\gamma\,\frac{(\partial_n\varphi+2\hat{k})}{\partial\gamma}
 -\delta\gb\,\partial_1\Big(\frac{\partial_n\varphi+2\hat{k}}{\pb\gb}\Big)+\ii\,\partial_2\delta\gb\,\frac{(\partial_n\varphi+2\hat{k})}{\pb\gb}\Big]\,.
 \label{eq:CLDbdy}
\end{equation}
To determine the boundary conditions, we need to impose
\begin{align}
    \delta (S_{\beta\gamma}+S_\kappa+S_{\CLD})\Big|_\partial =0 \, .
\end{align}
Since for D1-brane, $\delta\gamma,\delta\gb$ and their normal derivatives are all independent, $\delta S_{\CLD}\big|_\partial$ in \eqref{eq:CLDbdy} vanishes if and only if $(\partial_n\varphi+2\hat{k})=0$ on the boundary. Demanding the vanishing of the rest of parts of the action, we obtain
\begin{equation}
 \beta=\kap\,\pb\gb\,,\qquad \bb=\kap\,\partial\gamma\,,\qquad \partial_n\varphi+2\hat{k}=0\qquad\text{on }\partial\Sigma \, .
 \label{eq:D1bc}
\end{equation}
While this is not the most generic set of boundary conditions, in what follows, we will show that it is classically conformal. The first two conditions are the ``electric'' conditions for a charged open-string endpoint in an electric field, and the third is the Neumann condition for the composite dilaton field. Since $\beta$ is the momentum conjugate to $\gamma$, the first two conditions in \eqref{eq:D1bc} says that the momentum of the string endpoint along one light-cone coordinate equals the field strength times its velocity along the other.

The boundary equations follow from the classical variational principle and are classically conformal, i.e they imply $T=\bar T$ on the boundary for the classical solutions. We do not assert these equations as exact gluing relations among the quantum operators. The disc amplitudes are defined directly by the regulated worldsheet path integral, with free boundary values weighted by the boundary action and the composite-dilaton functional. The classical boundary equations characterize the stationary configurations of this integral. 



To check this conformality at the classical level, we first rephrase the Neumann condition on dilaton field, $\partial_n \varphi=0$ as the following: 
\begin{align}
    u(z)=\bar{u}(\bar{z}) \quad \text{at} \quad \text{Im}\,z=0 \, ,\quad \text{with} \quad u(z):=\partial\log \partial \gamma (z)\;  \text{and}\; \bar{u}(\bar{z}):=\bar{\partial}\log \bar{\partial} \bar{\gamma} (\bar{z}) \, .
\end{align}
Differentiating the relation on the boundary with respect to $\partial_1:= \partial +\bar{\partial}$, we thus obtain:   $\partial u =\bar{\partial} \bar{u}\quad \text{at} \quad \text{Im}\,z=0 \,$ .
The stress tensor of the worldsheet theory \cite{Komatsu-Maity1} reads
\begin{align}
    T(z)=-\beta \partial \gamma(z)+2q\left(\partial u-\frac{1}{2}u^2\right) \, ,
\end{align}
with its complex conjugate expression for $\bar{T}(\bar{z})$. Using the conditions in \eqref{eq:D1bc}, we thus clearly observe that $T(z)=\bar{T}(\bar{z})$ on the boundary.

\section{Disc partition function}\label{Disc_partition_function}
In this section, we compute the disc partition function of the D1-brane carrying $m$ units of flux. Its flux dependence resides in a single integral over the size of the disc image, which we regulate with a target-space cutoff similar to what has been employed in \cite{Komatsu-Maity2}. After renormalization of the brane tension and the $\theta$-angle, the result \eqref{final_partition} is finite and quadratic in the flux, which reproduces the instanton action \eqref{action_eigenvalue_instanton} up to the overall disc normalization, with no Born--Infeld corrections.

The disc partition function is computed without vertex operator insertions. Integrating out $\beta$ and $\bb$ localises the path integral on holomorphic maps $\gamma$ and antiholomorphic maps $\gb$, with free boundary values on the D1-brane. We use the M\"obius transformation $u=(z-y)/(z-\bar y)$ to map the upper half-plane to the unit disc, with an arbitrary interior point $y$ mapped to its centre. On the Euclidean contour, $\gb=\overline{\gamma}$, and the maps admit the expansions
\begin{equation}\label{maps}
    \gamma(u)=\sum_{n\geq 0}a_n u^n\,,
    \qquad
    \gb(\bar u)=\sum_{n\geq 0}\bar a_n\bar u^n\,.
\end{equation}
On the boundary, $u=e^{i\sigma}$, so the $a_n$ are the Fourier coefficients of the boundary map. With the overall disc normalization understood, the partition function takes the form
\begin{equation}
    \mathcal{Z}_{\mathrm{disc}}
    =\int [\mathfrak{D}\gamma\,\mathfrak{D}\gb]\,
    \exp\!\left[
        -S_\kappa[\gamma,\gb]
        -\Gamma_{\mathrm{kin}}[\gamma,\gb]
        -\Gamma_{\mathrm{curv}}[\gamma,\gb]
    \right].
\end{equation}
To express this functional integral in terms of the modes $a_n$, we evaluate the combined tension and flux term $S_\kappa$ and the kinetic and curvature terms of the composite dilaton on the maps~\eqref{maps}.

\paragraph{Disc partition function in terms of boundary modes.}  The combined tension and flux term localized at the holomorphic maps \eqref{maps} reads 
\begin{align}
    S_\kappa =\frac{\kappa}{2\pi}\int d^2u
    |\partial_u \gamma|^2 = \kap\sum_{n\geq 1} n |a_n|^2 \, ,
\end{align}
where we have used the conformal invariance of target area under the map $z\to u$ with $d^2u=idu\wedge d\bar{u}$. The composite dilaton $\varphi=\log(|\gamma'|^2/R^2)$ is harmonic as long as $\gamma'$ has no zeros inside the disc, which is the sector we consider first\footnote{We relegate the discussion of the sector with branch points of the disc maps to appendix \ref{folded_maps}.}. Writing 
\begin{equation}
    \gamma'(u)=a_1\,\ee^{F(u)}, \quad \text{with}\quad F(0)=0, \quad\text{and} \quad F=\sum_{k\ge1}F_ku^k\, ,
\end{equation}
the dilaton field takes the form, $\varphi=\log(|a_1|^2/R^2)+2\,{\rm Re}\,F$. The kinetic term of the CLD action thus takes the form
\begin{equation}
 \Gamma_{\rm kin}=\frac{q}{4\pi}\int_D d^2u\, 2\partial_u \varphi \partial_{\bar{u}}\varphi=\frac{q}{2\pi}\int_D d^2u\,|\partial_uF|^2=q\sum_{k\ge1}k\,|F_k|^2\,.
 \label{eq:Gkinmodes}
\end{equation}
This contributes to a Gaussian integral in the logarithmic derivative of the map, and not in the map itself. It thus penalizes the wiggly boundary curves but is blind to the overall size  $a_1$ of the image of the disc.

 Next we turn to the curvature term of the CLD action. On the unit disc the curvature resides on the boundary with unit geodesic curvature, $\hat{k}=1$ (so that $\chi_{\text{disc}}=\frac{1}{2\pi}\oint \hat{k}\,ds=1$). Hence the curvature contribution to the CLD action reads
\begin{equation}
 \Gamma_{\rm curv}=\frac q\pi\oint\varphi\,\dd s=2q\,\varphi(0)=2q\log\frac{|a_1|^2}{R^2}\, .
 \label{eq:Gcurvmodes}
\end{equation}

Now we collect all three contributions. Measuring the modes in units of $R$, the disc partition function is therefore
\begin{equation}
 \mathcal{Z}_{\rm disc}=\frac{\mathcal{N}_{D}}{\gs}\left(\frac{R}{|a_1|}\right)^{4q}\int\frac{\dd^2a_0}{R^2}\int\prod_{n\ge1}\frac{\dd^2a_n}{R^2}\,\exp\left[-\kappa\sum_{n\ge1}n|a_n|^2-q\sum_{k\ge1}k|F_k|^2\right]\,,
 \label{eq:discexplicit}
\end{equation}
and the zero mode, the position of the image on the brane, gives the area of the target torus, $\int\dd^2a_0=A$. The remaining integral over the size and shape of the image is non-Gaussian in the original modes, since the $F_k$ depend nonlinearly on the ratios $a_n/a_1$. The normalization prefactor $\mathcal{N}_D$ contains the Faddeev--Popov factor of the conformal Killing group, and the normalization of the zero mode. Note that at fixed shape, shrinking the disc image drives the composite dilaton to large negative values, enhancing the disc contribution by the curvature factor $(R/|a_1|)^{4q}$, since $q$ is positive.

\paragraph{Factorization into size and shape integrals.}

To compute the boundary mode integrals in \eqref{eq:discexplicit}, we trade the modes $a_1,a_2,\dots$ for the size $t:=|a_1|$, the phase $\theta_1$ of $a_1$, and the shape coefficients $F_k$. We can explicitly determine the map for the change of variables $\{a_n\}_{n\geq 2} \to \{ F_k\}_{k\geq 1}$ as the following:
\begin{equation}
    \gamma'(u)=\sum_{n=1}^{\infty} na_n u^{n-1} =a_1e^{\sum_{k=1}^{\infty} F_k u^k} \Rightarrow  a_{k+1}=\frac{a_1}{k+1}\big[F_k+\text{polynomial in }F_1,\dots,F_{k-1}\big] \, .
\end{equation}
The Jacobian matrix thus takes the triangular form whose determinant is easy to evaluate.
This gives us explicit expression for the change of the measure from $\{a_n\}_{n\geq 2} \to \{ F_k\}_{k\geq 1}$:  
\begin{equation}
 \prod_{n\ge1}\frac{\dd^2a_n}{R^2}=\frac{t\,\dd t\,\dd\theta_1}{R^2}\ \prod_{n\ge2}\frac{t^2}{R^2}\ \prod_{k\ge1}\frac{\dd^2F_k}{(k+1)^2}\,.
 \label{eq:jacobian}
\end{equation}
We regularise the infinite products using the spectrum of
\(D=\sqrt{-\partial_\sigma^2}\) on the boundary circle \(u=e^{i\sigma}\).
The holomorphic boundary modes satisfy \(D u^n=n u^n\) for \(n\geq1\),
so their spectral zeta function is the Riemann zeta function \(\zeta(s)\).
In the triangular change of variables, each \(F_k\) replaces \(a_{k+1}\).
We therefore retain the original mode labels \(n=k+1\) in the Jacobian.
Once \(a_1\) is integrated separately, the remaining spectrum starts at
\(n=2\) and has zeta function \(\zeta(s)-1\). Writing \(t=|a_1|\) and
using \(\zeta(0)=-\tfrac12\) and \(\zeta'(0)=-\tfrac12\log(2\pi)\),
we obtain
\begin{equation}
 \prod_{n\geq2}^{\zeta}\frac{t^2}{R^2}
 =\left(\frac{t^2}{R^2}\right)^{\zeta(0)-1}
 =\left(\frac{t}{R}\right)^{-3},
 \qquad
 \prod_{k\geq1}^{\zeta}(k+1)^{-2}
 =e^{2\zeta'(0)}
 =\frac{1}{2\pi}.
 \label{eq:appzeta}
\end{equation}

The free theory (\(q=0\)) provides a check on the power of \(t\) in
the Jacobian. In the original variables, the Gaussian integrals over
the oscillator modes factorise and give, in the same spectral prescription,
\begin{equation}
 Z_{\rm free}^{\rm osc}
 =\prod_{n\geq1}^{\zeta}
   \int_{\mathbb C}\frac{d^2a_n}{R^2}\,e^{-\kappa n|a_n|^2}
 =\prod_{n\geq1}^{\zeta}\frac{\pi}{\kappa n R^2}
 =\left(\frac{\kappa R^2}{\pi}\right)^{1/2}\frac{1}{\sqrt{2\pi}}.
 \label{eq:appgausscheck}
\end{equation}
In size and shape variables, writing \(a_1=t e^{i\theta}\), the factor
\((t/R)^{-3}\) in \eqref{eq:appzeta} combines with the polar measure
\(t\,dt\,d\theta/R^2\) to give \(R\,dt\,d\theta/t^2\). At fixed shape
\(F\), the action is \(S_\kappa=\kappa t^2 G[F]\), so the radial integral,
defined by analytic continuation, is proportional to
\((\kappa G[F])^{1/2}\). This reproduces the \(\kappa^{1/2}\) scaling
of the Gaussian determinant in \eqref{eq:appgausscheck}.

We can further rewite the combined tension and flux term of the action in terms of the target-space area swept out by one particular disc map:
\begin{equation}
    S_\kappa =\frac{\kappa}{2\pi} \int_{|u|<1} d^2u\, |\partial_u \gamma|^2=\frac{\kappa t^2}{2\pi} \int_{|u|<1} d^2u\, e^{2\,\text{Re}F(u)}:=\kappa \,t^2 G[F]  \, .
\end{equation}
The disc partition function \eqref{eq:discexplicit} thus factorises into shape and size integrals:
\begin{equation}\label{fixed_shape_integral}
 \mathcal{Z}_{\rm disc}=\frac{A\,R^{4q-1}}{\gs}\int\prod_{k\geq 1} \dd^2F_k\,\ee^{-q\sum_{k\geq 1}k|F_k|^2}\int_0^\infty\frac{\dd t}{t^{2+4q}}\,\ee^{-\kappa\, G[F]\,t^2}\,.
\end{equation}
Further substituting $s=t\sqrt{G[F]}$ removes $G[F]$ from the integrand of the size integral, and we obtain
\begin{equation}
 \int_0^\infty\frac{\dd t}{t^{2+4q}}\,\ee^{-\kappa \,G[F]t^2}=G[F]^{\,2q+\frac12}\int_0^\infty\frac{\dd s}{s^{2+4q}}\,\ee^{-\kappa s^2}\,,
 \label{eq:sizeint}
\end{equation}
so that the entire dependence on $\kappa$, hence on the flux, comes from the one-dimensional integral over the size of the image.


\paragraph{Target space regularization and the size integral.}

At $q=1$, the size integral in \eqref{eq:sizeint} is dominated by and divergent at the collapsed map $s\to0$, where $\varphi\to-\infty$ on the whole disc. This is the same singularity as at the interaction points $Z_I$ of \cite{Komatsu-Maity2}, where $\partial\rho=0$ and $\varphi\to-\infty$ locally, and so we regularize it in the same way. In \cite{Komatsu-Maity2}, the divergence is cut off not on the worldsheet but in the target space where a small disc of radius $r$ on the $\rho$-plane is excised around the image of the branch point. The analogue for our empty disc is to exclude the images that are smaller than the target-space cutoff:
\begin{equation}
 s\;\ge\;\rc R\,,
 \label{eq:targetcutoff}
\end{equation}
where $\rc$ is analogue of the dimensionless cutoff of \cite{Komatsu-Maity2}. The size integral is then an incomplete gamma function, and we can expand it at small cutoff:
\begin{align}
 I_1(\kap)&\equiv\int_{\rc R}^\infty\frac{\dd s}{s^{6}}\,\ee^{-\kap s^2}=\frac12\,\kap^{5/2}\,\Gamma\big(-\tfrac52,\kap\rc^2R^2\big)\nonumber\\
 &=\frac{1}{5(\rc R)^{5}}-\frac{\kap}{3(\rc R)^{3}}+\frac{\kap^2}{2\,\rc R}-\frac{4\sqrt\pi}{15}\,\kap^{5/2}+\frac{\kap^3\,\rc R}{6}+\cO(\rc^3)\,.
 \label{eq:I1}
\end{align}
The structure of this expansion is crucial to our analysis. The terms polynomial in $\kap$ come from the region near the cutoff, $s\sim\rc R$, where $\ee^{-\kap s^2}$ can be expanded and they come with inverse powers of the cutoff. The single non-analytic term $\kap^{5/2}$ comes from the region $s\sim\kap^{-1/2}$ where the combined tension and flux, $\kappa$ competes with the dilaton contribution, and is cutoff independent. The terms of order $\kap^3$ and higher vanish with the cutoff.

\paragraph{Renormalization of string coupling and regulated disc partition function.}

Similar to \cite{Komatsu-Maity2}, we renormalize the target space cutoff $r_c$ into the string coupling
\begin{equation}
 \boldsymbol{\gs}=(2\rc)^q\,\gs\, .
 \label{eq:KMren}
\end{equation}
We keep the physical string coupling $\boldsymbol{\gs}$  fixed, which enters the dictionary of the duality \eqref{eq:dictionary}. In terms of $\boldsymbol{\gs}$, the regulated disc partition function thus reads
\begin{equation}
\begin{split}
\mathcal{Z}^{\text{regulated}}_{\rm disc}&=\frac{AR^2}{\boldsymbol{\gs}}\mathcal{N}_D \int\prod_{k\geq 1} \dd^2F_k\,\ee^{-\sum_{k\geq 1}k|F_k|^2}G[F]^{\frac{5}{2}} \left[ \frac{2}{5(\rc R)^{4}} -\frac{2\kap}{3(\rc R)^{2}}+\kap^2 +\mathcal{O}(r_c) \right]\, \\
&=4\pi^2 c_D \frac{\N_c}{r}\left[\frac{A}{2\pi^2\lambda}\left( \frac{2/5}{(r_cR)^4}-\frac{\lambda\pi/3}{(r_cR)^2}+\frac{\lambda^2\pi^2}{4}\right) +\frac{2\ii m}{\lambda}\left(-\frac{1/3}{(r_cR)^2}+\frac{\lambda\pi}{2} \right) -\frac{2\pi^2m^2}{\lambda A}+\mathcal{O}(r_c)\right] \, ,
\end{split}
\label{eq:sizeshape}
\end{equation}
where in the second line above, we have used the duality dictionary \eqref{eq:dictionary}, and $c_{\rm D}$ is defined to be the disc normalization containing the shape integrals: 
\begin{equation}\label{eq:c_D}
    c_D= \mathcal{N}_{D} \int\prod_{k\geq 1} \dd^2F_k\,\ee^{-\sum_{k\geq 1}k|F_k|^2}G[F]^{\frac{5}{2}} 
\end{equation}
First we consider the vacuum energy contribution to the disc partition function in \eqref{eq:sizeshape} when the D1-brane carries no flux, i.e $m=0$. Its divergent part corresponds to the images of arbitrarily small discs. The factor \(A\) arises because such a disc can sit anywhere on the wrapped D1. On the flat D1 worldvolume, we can always add a local term with no fields or derivatives,
$S_{\rm ct}=T_{\rm ct}(r_c)\int_{\Sigma_{\rm D1}}d^2x\,\sqrt{h} =T_{\rm ct}(r_c)A$, with \(\Sigma_{\rm D1}\) being the target torus. Since the connected disc enters the brane weight as \(e^{Z_{\rm disc}}\), adding this counterterm to the Euclidean action shifts the exponent to $(Z_{\rm disc}-T_{\rm ct}A)$. Cancelling the $r_c^{-4}$ and $r_c^{-2}$ divergences fixes the divergent part of $T_{\rm ct}$. One can still shift $T_{\rm ct}$ by a finite constant, changing the reference energy of the wrapped brane. The finite contribution $\sim \lambda^2$ can be absorbed this way. It is the counterpart, for the brane, of the area term by which the partition function of 2d YM is ambiguous \cite{Witten91}.


Next for the term linear in the amount of flux, we recall that  on the wrapped D1, flux is given by \(m=(2\pi)^{-1}\int_{T^2}F\). We can therefore add to the Euclidean brane action a local counterterm, $S_{\rm ct}^{E}=-\frac{i\,\delta\theta(r_c)}{2\pi}\int_{T^2}F$ which contributes to the brane weight as $e^{-S_{\rm ct}^{E}}=e^{i\,\delta\theta(r_c)m}$. The divergent part of \(\delta\theta(r_c)\) is fixed by $r_c^{-2}$ divergence in the linear flux term in \eqref{eq:sizeshape}  . The finite cross term at linear order in $m$ can therefore be absorbed into the renormalized
worldvolume \(\theta\)-angle. 


The quadratic flux dependent term is finite, cutoff independent and universal, it is the Maxwell action of the flux. All other higher order terms $\kappa$ in \eqref{eq:sizeshape} vanish as the cut-off is removed, $r_c\to 0$, and thus there is no Born--Infeld corrections.

We conclude that after dropping off all possible counterterms, the renormalized disc partition function reads,
\begin{equation}\label{final_partition}
 \boldsymbol{\mathcal{Z}}^{\rm ren}_{\rm disc}=-\;\frac{2\pi^2 \N_c m^2}{\lam A}\, ,
\end{equation}
which exactly reproduces\footnote{\label{footnote_3}At generic $q$, the coefficient of $\kap^n$ in the regulated partition function \eqref{eq:sizeshape} scales as $\rc^{\,2n-1-3q}$. The quadratic term therefore scales as $\rc^{\,3-3q}$: it vanishes with the cutoff for $q<1$ and diverges for $q>1$, and is cutoff independent at $q=1$. The quadratic flux dependence of the instanton action is thus reproduced precisely at $q=1$, the value at which the conformal anomaly of the worldsheet theory~\eqref{eq:KMaction} cancels.} the quadratic flux dependence of the instanton action \eqref{action_eigenvalue_instanton} with no Born--Infeld correction, provided 
\begin{equation}
  c_{\rm D}=\frac{r}{4\pi^2}\,,
 \label{eq:F2}
\end{equation}
Thus the normalization ambiguity $r$ of the dictionary \eqref{eq:dictionary} is fixed by computing the disc normalization $c_D$. This parallels the identification of the ZZ disc action in \(c=1\)
string theory with the single-eigenvalue bounce action \(2\pi\mu\)
in the dual matrix model \cite{KlebanovMaldacenaSeiberg2003}.

The finite terms that were absorbed into the tension and the $\theta$-angle
are of interest in their own right. If no finite counterterms are added, the renormalized disc partition
function is therefore, with \eqref{eq:F2},
\begin{equation}
 \frac{N_c}{2\lambda A}\left(\frac{\lambda A}{2}+2\pi\ii m\right)^{2}
 =\frac{N_c\lambda A}{8}+\ii\pi N_c m-\frac{2\pi^2N_cm^2}{\lambda A}\, .
 \label{eq:perfect-square}
\end{equation}
The gauge theory has a counterpart of each term. The weight
$(-1)^{m(N_c-1)}e^{-S_m}$ of the winding eigenvalue, divided by the Boltzmann weight $e^{-\epsilon_{\rm F}L_E}$ of an eigenvalue at the Fermi level~\cite{Douglas93}, $\epsilon_{\rm F}\simeq N_c\lambda L/8$, has this exponent at leading order in $N_c$. Up to its sign, the first term is also the exponent of the real instanton discussed in section~\ref{sec:conclusion}. A finite shift of $T_{\rm ct}$ thus corresponds to a choice of the state with which the brane is compared, and the difference \eqref{final_partition} between the sectors with and without flux does not depend on this choice.

\section{Disc one-point function}\label{Disc_one_point_function}
In this section, we compute the disc one-point function of the winding-$w$ vertex operator on the D1-brane carrying $m$ units of flux. The path integral localizes on maps whose boundary curve winds $w$ times around the spatial circle, and the straight curve at fixed Euclidean time is a stable saddle. Up to an overall coefficient, the result \eqref{final_one-point} has the position dependence of a primary of weights $(1,1)$ and carries the phase with which a single holonomy eigenvalue contributes to $\operatorname{tr}U^w$.

\begin{figure}[htb!]
\centering
\begin{adjustbox}{max width=\textwidth}
\begin{tikzpicture}[scale=1.0, every node/.style={font=\scriptsize}]
\fill[gray!20] (-5.2,0) rectangle (-2.2,1.3);
\draw[red, line width=1.4pt, -{Stealth[length=2mm]}] (-5.2,0) -- (-2.2,0);
\node[black, anchor=north west] at (-5.2,-0.04) {$X^0_E=0$: the brane};
\fill[blue!60!black] (-3.7,0.7) circle (1.7pt);
\node[right] at (-3.62,0.7) {$V_w(z_0,\bar{z}_0) $};
\draw[gray] (-3.7,-0.7) circle (1.7pt);
\node[gray, right] at (-3.62,-0.7) {$\bar z_0$};
\draw[gray, densely dotted] (-3.7,0.7) -- (-3.7,-0.7);
\draw[-{Stealth[length=2.6mm]}, line width=1.0pt] (-2.0,0.75) -- (-0.05,0.75) node[midway, above=1pt] {$u=\dfrac{z-z_0}{z-\bar z_0}$};
\coordinate (C) at (1.8,0.3);
\fill[gray!20] (C) circle (1.6);
\draw[red, line width=1.4pt] (C) circle (1.6);
\node[black, anchor=north] at ($(C)+(0,-1.66)$) {$|u|=1$: the brane};
\draw[gray, densely dashed, line width=0.8pt] (C) -- ($(C)+(1.6,0)$);
\node[gray, anchor=north] at ($(C)+(1.05,-0.04)$) {cut};
\fill[blue!60!black] (C) circle (1.9pt);
\node[anchor=north, align=center] at ($(C)+(-0.1,-0.5)$) {$V_w$};
\draw[blue, thick, -{Stealth[length=1.8mm]}] ($(C)+(25:0.4)$) arc (25:335:0.4);
\node[black, anchor=south] at ($(C)+(0,0.46)$) {$X^1\to X^1+2\pi wR$};
\fill[black] ($(C)+(1.6,0)$) circle (1.9pt);
\node[anchor=west, align=left] at ($(C)+(1.72,0.0)$) {$u=1$};
\fill[orange!80!black] ($(C)+(50:1.6)$) circle (1.6pt);
\node[anchor=south west] at ($(C)+(50:1.64)$) {$u=\ee^{\ii\theta}$};
\node[font=\small] at (-0.4,-2.45) {(a) the disc frame};
\draw[-{Stealth[length=3mm]}, line width=1.2pt] (3.8,-1.35) -- (6.5,-1.35) node[midway, above=1pt] {$\gamma=-\ii wR\log u+G(u)$};
\begin{scope}[xshift=9.9cm]
\fill[green!10! yellow! 10] (-2.3,-1.4) rectangle (4.7,3.85);
\node[black, anchor=north east, align=right] at (4.65,4.5) {D1 worldvolume $(X^1,X^0_E)$};
\draw[->] (-2.5,-1.55) -- (-2.5,4.05) node[above] {$X^0_E$};
\draw[->] (-2.5,-1.55) -- (4.9,-1.55) node[right] {$X^1$};
\fill[gray!20] (-1.4,3.0) -- (-1.4,-0.14) plot[domain=180:360, samples=90, variable=\t, smooth] ({1.4*cos(\t)}, {0.3*sin(\t)+0.15*sin(2*\t)+0.09*cos(3*\t)-0.05}) -- (1.4,3.0) arc (0:180:1.4 and 0.3) -- cycle;
\draw[blue!60!black, thick] (-1.4,-0.14) -- (-1.4,3.0);
\draw[blue!60!black, thick] (1.4,0.04) -- (1.4,3.0);
\draw[blue!60!black, densely dashed] (0,3.0) ellipse (1.4 and 0.3);
\node[blue!60!black, anchor=south] at (-0.1,3.4) {$V_w\; (X^0_E\to+\infty)$ };
\node[blue!60!black, anchor=west, align=left] at (1.55,2.6) {cutoff $|z-z_0|=\epsilon$};
\draw[blue!60!black, thick, -{Stealth[length=1.8mm]}] plot[domain=195:345, samples=40, variable=\t] ({1.4*cos(\t)}, {3.0+0.3*sin(\t)});
\draw[gray, densely dashed] (0,0.02) -- (0,2.7);
\draw[gray, densely dashed] plot[domain=0:180, samples=40, variable=\t] ({1.4*cos(\t)}, {0.3*sin(\t)});
\draw[gray, thick] plot[domain=180:360, samples=40, variable=\t] ({1.4*cos(\t)}, {0.3*sin(\t)});
\node[gray, anchor=east] at (-1.5,0.0) {$\tau$};
\draw[red, line width=1.3pt] plot[domain=180:360, samples=90, variable=\t, smooth] ({1.4*cos(\t)}, {0.3*sin(\t)+0.15*sin(2*\t)+0.09*cos(3*\t)-0.05});
\draw[red, line width=1.0pt, densely dashed] plot[domain=0:180, samples=90, variable=\t, smooth] ({1.4*cos(\t)}, {0.3*sin(\t)+0.15*sin(2*\t)+0.09*cos(3*\t)-0.05});
\node[black, anchor=west, align=left] at (1.55,-0.55) {brane curve};
\node[font=\small] at (1.1,-2.45) {(b) the image in the target with the string ending on the brane};
\end{scope}
\end{tikzpicture}
\end{adjustbox}
\caption{(a)~The M\"obius map \eqref{eq:appmoebius} takes the UHP to the unit
disc, with the brane on the unit circle and the winding vertex operator
\eqref{eq:Vw} at the centre, around which $X^1$ advances by $2\pi wR$.
(b)~The localized map \eqref{eq:appdiscmap} then sends the punctured disc to a
semi-infinite cylinder of circumference $2\pi|w|R$ in the target, with the
vertex operator at $X^0_E\to+\infty$, beyond the cutoff $|z-z_0|=\epsilon$.
For every map in the path integral, the cylinder ends on the brane along a
closed curve (red) that winds $w$ times around the spatial circle. The
straight curve at its mean Euclidean time $\tau$ (grey) is the saddle.}
\label{fig:discframe}
\end{figure}
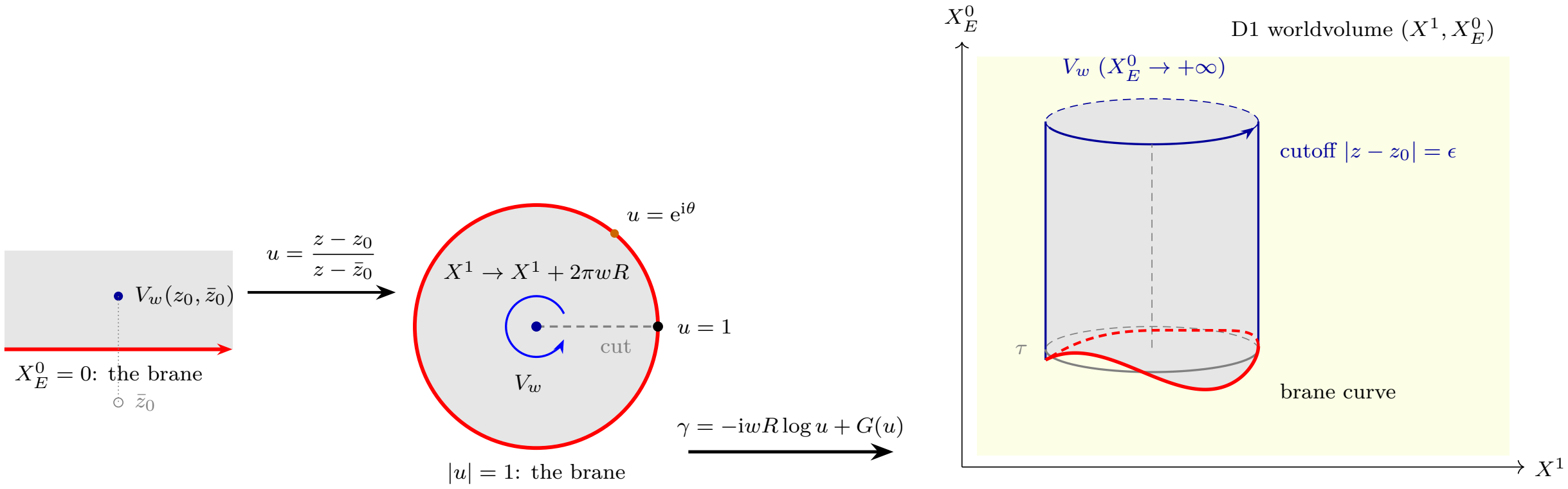

To compute the disc one-point function, we insert the following vertex operator at $z_0=x_0+\ii y_0$ on the UHP:
\begin{equation}
 V_w(z_0)=\ee^{\,\ii wR\int^{z_0}(\beta\,\dd z-\bb\,\dd\bar z)}\,\ee^{-\ii EX^0(z_0)}\,, \quad \text{with} \quad E=\lam\pi Rw \, .
 \label{eq:Vw}
\end{equation}
\paragraph{The localization.} The winding phase in the vertex operator is linear in $\beta$, so it combines with the other $\beta$-dependent part of the action and similar to the analysis in \cite{Komatsu-Maity1},we obtain
\begin{equation}
 S_{\beta}=\int\frac{\dd^2z}{2\pi}\,\beta\,\pb\big[\gamma+\ii wR\log(z-z_0)\big]\, .
 \label{eq:appSbeta}
\end{equation}
Integrating out $\beta$ in the string path integral thus localizes the map $\gamma(z)$ to
 \begin{align}
     \gamma(z)=-\ii wR\log(z-z_0)+g(z) \, ,
 \end{align}
where $g(z)$ is a holomorphic function of $z$. Similarly $\bar{\gamma}(z)$ localizes to $\gb=\ii wR\log(\bar z-\bar z_0)+\bar g(\bar z)$ with $\bar g$ being antiholomorphic. On the sphere, $g$ would be entire and regular at infinity, hence must be a constant \cite{Komatsu-Maity2}. On the UHP, it is any holomorphic function with the boundary values that the D1-brane leaves free. The M\"obius map
\begin{equation}
 u=\frac{z-z_0}{z-\bar z_0}\,,\qquad z-\bar z_0=\frac{2\ii y_0}{1-u}\,,
 \label{eq:appmoebius}
\end{equation}
sends the UHP to the unit disc, $z_0$ is mapped to the center of the disc $u=0$, and the boundary point $z=\infty$ to $u=1$. In terms of the $u$-coordinates, the localized maps $\gamma$ can be rephrased as
\begin{equation}
 \gamma(u)=-\ii wR\log u+G(u)\,,\qquad G(u)=g(z(u))-\ii wR\log\frac{2\ii y_0}{1-u}\,,
 \label{eq:appdiscmap}
\end{equation}
and regularity of the boundary data at the ordinary boundary point $u=1$ becomes the statement that $G$ is holomorphic on the closed disc:
\begin{align}
    G(u)=\sum_{n\geq 0} c_n u^n,\quad \bar{G}(\bar{u})= \sum_{n\geq 0} \bar{c}_n \bar{u}^n \, .
\end{align}
that is, $g(z)=\ii wR\log(z-\bar z_0)+(\text{regular})$. 
Regularity at the unmarked boundary point \(u=1\) is the disc analogue
of the condition imposed on sphere maps in \cite{Komatsu-Maity2}. In the absence
of a vertex insertion at \(z=\infty\), analyticity there requires the
total winding to vanish, giving the factor \(\delta_{\sum_k w_k,0}\). On the boundary of the disc, \(u=\ee^{\ii\theta}\), the winding and
shape dependence of the map take the form
\begin{equation}
 \begin{aligned}
  X^1(\theta)= wR\,\theta + \operatorname{Re}G(\ee^{\ii\theta})\,, \quad \text{and}\quad
   X^0_E(\theta)= \operatorname{Im}G(\ee^{\ii\theta})\,,
 \end{aligned}
 \label{eq:appbvalues}
\end{equation}
where \(\bar G(\bar u)=\overline{G(u)}\) on the Euclidean contour.
Since \(G\) is single-valued, \(X^0_E\) returns to its initial value
as \(\theta\) runs from \(0\) to \(2\pi\), while \(X^1\) advances by
\(2\pi wR\). Thus, for every map contributing to the one-point function
of the winding vertex \eqref{eq:Vw}, the string boundary traces a closed
curve on the D1-brane with spatial winding \(w\). In the logarithmic
coordinate \(-\ii wR\log u\), the punctured disc is a semi-infinite
cylinder of circumference \(2\pi |w|R\), whose finite end maps to this curve (Fig.~\ref{fig:discframe}).

The nonzero modes \(c_n\), \(n\geq1\), in \(G(u)=\sum_{n\geq0}c_nu^n\)
describe deformations of the boundary curve. Its Euclidean-time zero
mode, \(\tau\equiv\operatorname{Im}c_0\), is the average of
\(X^0_E(\theta)\) over the boundary angle \(\theta\). The remaining
zero mode, \(\operatorname{Re}c_0\), translates the curve rigidly
along the spatial circle. By translation invariance, the one-point
function is independent of this choice of spatial origin.

\paragraph{Action on the localized map.}
To compute the string path integral at the localized maps \eqref{eq:appdiscmap}, we excised a disc $|z-z_0|=\epsilon$ at the insertion point of the vertex operator. As will be shown below, the dependence on this regulator disappears in the string path integral.

We can determine the cut-off dependent Euclidean time where the vertex operator is inserted. For that, we note that the cut-off disc $|z-z_0|=\epsilon$ in the $z$-plane corresponds to one with radius $|u|=\epsilon/|z-\bar{z}_0|\simeq \epsilon/(2y_0)$ on the $u$-plane. Thus we obtain:
\begin{align}
    X^0_E\Big|_{|z-z_0|=\epsilon}= -wR\log\left(\frac{\epsilon}{2y_0}\right)+\text{Im}\,G\left(|u|=\frac{\epsilon}{2y_0}\right)\simeq wR \log \frac{2y_0}{\epsilon}+\tau\, ,
\end{align}
where in the second step, we have ignored non-zero modes of $G(u)$ which vanish as $\epsilon\to 0$. We thus define the ``height'' of the half-cylinder between the boundary curve and the image of the cutoff circle to be
\begin{align}
T:=  X^0_E\Big|_{|z-z_0|=\epsilon} -\tau = wR \log \frac{2y_0}{\epsilon} \, .
\end{align}
Now we compute the tension term in our worldsheet action at the localized maps \eqref{eq:appdiscmap}:
\begin{align}
   S_\lambda= \frac{\lambda w^2R^2}{4}\int \frac{d^2 u}{|u|^2}-i \frac{\lambda wR}{4}\int d^2u \, \left(  \frac{\overline{ G'(u)}}{u}-\frac{G'(u)}{\bar{u}}\right)+\frac{\lambda}{4}\int d^2u \,|G'(u)|^2  \, .
\end{align}
It is easy to check that the middle term above vanishes since when written in polar coordinates of $u=|u|e^{i\theta_u}$, it always have an integral over periodic phase $\int_0^{2\pi} d\theta_u \, e^{-in\theta_u}$ which vanishes. The first term gives the cut-off dependence when computed between $|u|=\epsilon/(2y_0)$ and $|u|=1$:
\begin{align}
    \frac{\lambda w^2R^2}{4}\int_{|u|=\frac{\epsilon}{2y_0} }^{|u|=1} \frac{d^2 u}{|u|^2}= \lambda\pi w^2 R^2 \log \frac{2y_0}{\epsilon}= ET \, ,
\end{align}
while the last term gives the contribution from the target space fluctuations of the brane curve: 
\begin{align}
    \frac{\lambda}{4}\int d^2u \,|G'(u)|^2  =   \frac{\lambda \pi}{2} \sum_{n\geq 1} n |c_n|^2 \, .
\end{align}
Combining with the vertex operator insertions, we observe that the dependence on divergent $T$ cancel out: 
\begin{align}
    e^{-S_\lambda} \, e^{-iEX^0(|z-z_0|=\epsilon)}=e^{E\tau - \frac{\lambda \pi}{2} \sum_{n\geq 1} n|c_n|^2 } \, .
\end{align}
This is the disc version of the cancellation of the cutoff dependence between the tension term and the vertex operators in \cite{Komatsu-Maity2}. The remaining factor $\ee^{E\tau}$ is the Euclidean propagator of the winding string between the brane curve and vertex insertion, and we will factor out this external-state dependence below in defining the disc one-point coefficient.

The CLD action at the localized map, $\Gamma_\CLD[\gamma]$ is a non-quadratic functional of the $c_n$. We split it into two parts: $\Gamma_\CLD[\gamma]=\Gamma_\CLD[\gamma_0]+\Delta\Gamma[\{c_n\}]$ with $\gamma_0$ the map at $c_{n\geq 1}=0$ and $\Delta\Gamma[\{0\}]=0$. In what follows, we will observe that the saddle map has $c_{n\geq 1}=0$ and thus we just need to evaluate $\Gamma_\CLD[\gamma_0]$.

\paragraph{Flux on the fluctuating map.} 
For the gauge field we take the field strength and the $X^1$-periodic gauge as
\begin{equation}
 F=\frac{2\pi m}{A}\,\dd X^0_E\wedge\dd X^1\,,\quad\text{and}\quad \mathcal{A}=\Big(\frac{\theta_0}{2\pi R}+\frac{2\pi m}{A} X^0_E\Big)\,\dd X^1\,,
 \label{eq:appF}
\end{equation}
We now compute the Wilson phase \(e^{i\oint_C\mathcal A}\) for the curve \(C\) traced by the string boundary on the D1-brane. It has two contributions: a straight string winding \(w\) times around the spatial circle picks up \(e^{iw\theta(\tau)}\), and deforming that string adds a phase determined by the flux through the signed area between the deformed curve and the straight one.

Along the disc boundary, $u=e^{i\sigma}$ and we write
$X^1+iX^0_E=c_0+wR\sigma+\widetilde G(\sigma)$, with $\widetilde G(\sigma)=\sum_{n\geq1}c_n e^{in\sigma}$.
Upon pulling back \eqref{eq:appF} to $C$, the terms linear in
$\widetilde G$ integrate to zero by periodicity and the absence of a zero mode.
Fourier orthogonality further gives
$\oint \text{Im}\,\widetilde G\,\dd(\text{Re}\,\widetilde G)
=-\pi\sum_{n\geq1}n|c_n|^2$, so the Wilson phase reads
\begin{equation}
 e^{i\oint_C\mathcal A}
 = e^{iw\theta(\tau)}
   \exp\!\left[-\frac{2\pi^2 i m}{A}\sum_{n\geq1}n|c_n|^2\right],
 \quad\text{with}\quad
 \theta(\tau)=\theta_0+\frac{2\pi m}{L_E}\,\tau\,,
 \label{eq:appWilsonPhase}
\end{equation}
where $L_E=A/(2\pi R)$ is the Euclidean-time period. The fluctuation term
thus shifts the coefficient of $\sum_{n\geq1}n|c_n|^2$ in the disc action
from $\lambda\pi/2$ to $\kappa=\lambda\pi/2+2\pi^2 i m/A$. Collecting the above results, the one-point function at fixed emission time $\tau$ reads,
\begin{equation}
\langle V_w(z_0)\rangle_{{\rm D1},\theta}=\mathcal{N}_{D1}\, \ee^{E\tau}\,\ee^{\ii w\theta(\tau)}\int\prod_{n\ge1}\dd^2c_n\,\exp\Big[-\kap\sum_{n\ge1}n\,|c_n|^2-\Delta\Gamma[\{c_n\}]\Big]\, \ee^{-\Gamma_\CLD[\gamma_0]} \, ,
 \label{eq:oneptmaster}
\end{equation}
where $\mathcal{N}_{D1}$ captures the constant factors from the measure and the conformal Killing group.

\paragraph{Saddle map.} In \eqref{eq:appdiscmap}, the vertex fixes the logarithmic part of the map, while the coefficients \(c_{n\ge1}\) describe deformations of its boundary. Now we will demonstrate that the straight winding string, with every \(c_{n\ge1}=0\), is a saddle. There are two steps to the argument. A rotation symmetry establishes that it is stationary, while the tension term and the dilaton action, both of positive real part, establish its stability.

Under a rotation $u\to\ee^{\ii\alpha}u$ of the disc, the map \eqref{eq:appdiscmap} shifts as 
\begin{equation}
    \gamma(u)\to-\ii wR\log u+wR\alpha+G(\ee^{\ii\alpha}u) \, .
\end{equation}
Thus the singular part of $\gamma(u)$ is shifted by the constant $wR\alpha$, which corresponds to a translation of the target along $X^1$, and the fluctuation coefficients get phase, $c_n\to\ee^{\ii n\alpha}c_n$. The tension, the CLD action and the holonomy \eqref{eq:appWilsonPhase} are invariant under both operations. The gauge we have chosen in \eqref{eq:appF} does not depend on $X^1$ either. Thus the total shape weight in \eqref{eq:oneptmaster} is invariant under the rotation, and hence it cannot contain terms linear in any $c_n$ with $n\ge1$. This proves that $c_n=0$ is a stationary point for every $\kap$ and $q$.

To show that the saddle is smooth and non-degenerate, we note that
$u\,\partial_u\gamma=-\ii wR+u\,G'(u)$ cannot vanish for
$\sup_D|u\,G'(u)|<wR$. A sufficiently small deformation therefore
introduces no zero of $\partial_u\gamma$, whose pole at $u=0$ is fixed
by the winding vertex, and the composite dilaton
$\varphi=\log(|\partial_u\gamma|^2/R^2)$ varies smoothly around the
saddle. Writing $\partial_u\gamma=-(\ii wR/u)\,\ee^{f(u)}$ with
$f(u)=\sum_{k\geq1}f_ku^k$, the terms of the CLD action linear in $f$
cancel, and one finds, as in \eqref{eq:Gkinmodes},
$\Delta\Gamma=q\sum_{k\geq1}k|f_k|^2\geq0$, with
$f_n=\ii n c_n/(wR)$ to lowest order. Note that the contribution from the winding pole $-il/u$ of $\partial_u\gamma$ is retained in the saddle map, $\Gamma_{\text{CLD}}[\gamma_0]$ in \eqref{eq:oneptmaster}. The action for deformation of the boundary curve in the exponent of
\eqref{eq:oneptmaster} is thus
\begin{equation}
 \kap\sum_{n\ge1}n|c_n|^2+\Delta\Gamma[\{c_n\}]
 =\sum_{n\ge1}\Big(\kap\,n+\frac{q\,n^3}{w^2R^2}\Big)|c_n|^2+\cO(c^3)\,,
\end{equation}
and since ${\rm Re}\,\kap>0$, every nonzero shape deformation costs
positive real action.


The saddle map
\begin{equation}
\gamma_0(z)=c_0-iwR\log\frac{z-z_0}{z-\bar z_0}\, ,
 \label{eq:splus}
\end{equation}
is a real saddle, its boundary values are real (up to the constant $c_0$, whose imaginary part is $\tau$) and run once over $[0,2\pi wR)$. Thus the boundary curve is the straight line at the fixed Euclidean time $\tau$, winding $w$ times. This is the geodesic that the dilaton condition requires, and indeed $\partial_n\varphi=0$ holds on the real axis for this map (argued below), so the natural boundary conditions \eqref{eq:D1bc} are satisfied at the saddle, as they must be.

Note that the nature of the fluctuations around the saddle is decided by ${\rm Re}\,\kap$. Since ${\rm Re}\,\kap=\lambda\pi/2>0$ and the Gaussian weight in \eqref{eq:oneptmaster} is damped with the flux producing an oscillating phase, the integral over the shape of the curve converges, and the saddle is a genuine minimum of the real part of the action.

\paragraph{CLD action at the saddle map.}

On the saddle \eqref{eq:splus}, the chiral linear dilaton field has the expression,
\begin{equation}
 \varphi=\log\frac{\partial\gamma_0\,\pb\gb_0}{R^2}=\log(4w^2y_0^2)-\log|z-z_0|^2-\log|z-\bar z_0|^2\, .
 \label{eq:phidisc}
\end{equation}
Since the map $\partial\gamma_0$ has no zeros on the UHP, there is no interaction point, and we don't need any target space regularization. This is indeed consistent with the fact that the disc one-point function is independent of the string coupling since its Euler character vanishes, thus we shouldn't expect any target space renormalization here.

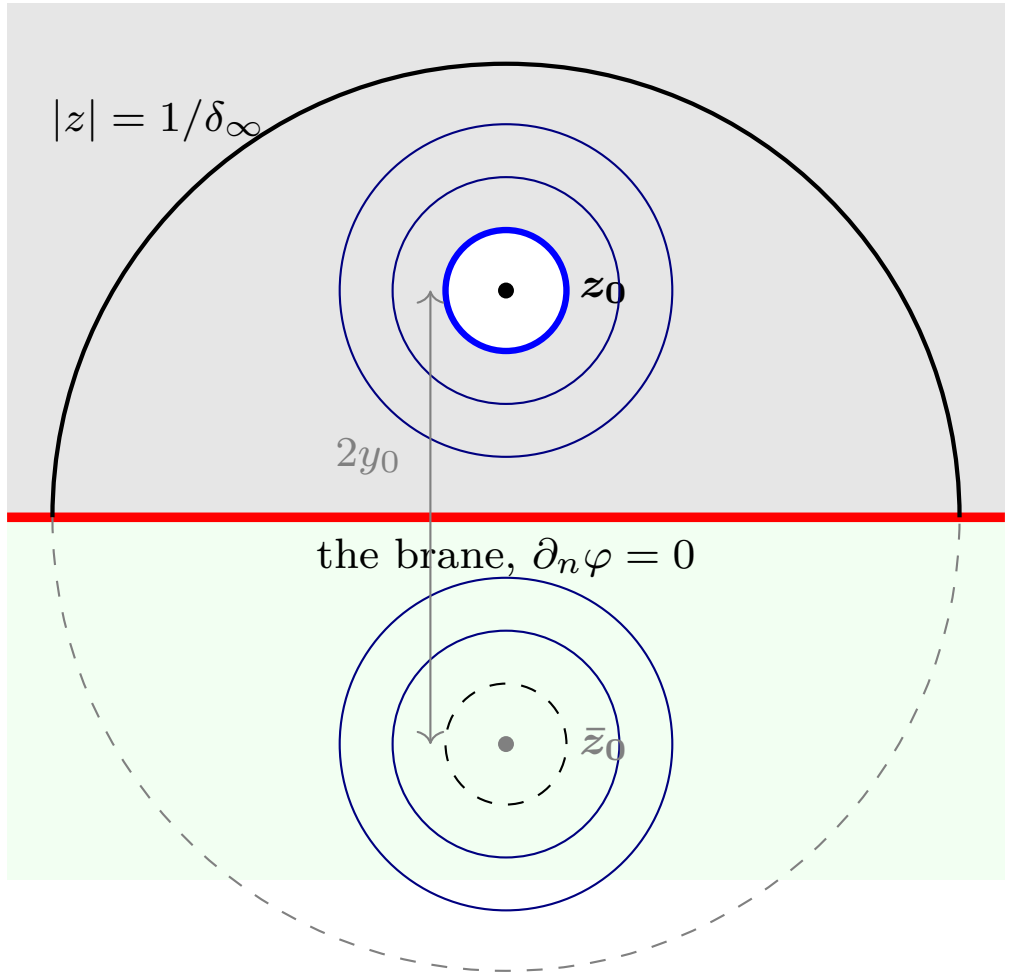
\begin{figure}[!htb]
\centering
\begin{tikzpicture}[scale=1.0, every node/.style={font=\scriptsize}]
 \fill[gray!20] (-3.3,0) rectangle (3.3,3.4);
 \fill[green!5] (-3.3,-2.4) rectangle (3.3,0);
 \draw[red, line width=1.8pt] (-3.3,0) -- (3.3,0);
 \node[black, below] at (0,-0.005) {the brane, $\partial_n\varphi=0$};
 \draw[thick] (-3.0,0) arc (180:0:3.0);
 \draw[gray, dashed] (-3.0,0) arc (180:360:3.0);
 \node[above] at (-2.3,2.35) {$|z|=1/\delta_\infty$};
 \fill[white] (0,1.5) circle (0.4); \draw[blue, very thick] (0,1.5) circle (0.4);
 \fill (0,1.5) circle (1.5pt); \node[right] at (0.35,1.5) {$\boldsymbol{z_0}$};
 \draw[blue!50!black, thin] (0,1.5) circle (0.75); \draw[blue!50!black, thin] (0,1.5) circle (1.1);
 \draw[blue!50!black, thin] (0,-1.5) circle (0.75); \draw[blue!50!black, thin] (0,-1.5) circle (1.1);
 \draw[dashed] (0,-1.5) circle (0.4); \fill[gray] (0,-1.5) circle (1.5pt); \node[right, gray] at (0.35,-1.5) {$\boldsymbol{\bar z_0}$};
 \draw[<->, gray, thin] (-0.5,1.5) -- (-0.5,-1.5); \node[gray, left] at (-0.55,0.4) {$2y_0$};
\end{tikzpicture}
\caption{To regulate the divergences in the CLD action $\Gamma[\gamma_0]$ at the saddle map, we excise small
disc around the vertex operator insertion point at $z=z_0$, and around the point at infinity $(z_\infty,\bar{z}_\infty)$. The figure shows these two excised regions and those of the mirror-symmetric sphere two-point function. Since the level lines of $\varphi$ are symmetric about the brane, the brane does not contribute to $\Gamma[\gamma_0]$.}
\label{fig:discreg}
\end{figure}

The CLD action can be evaluated in the same way it has been computed in \cite{Komatsu-Maity2}. We excise discs around the puncture at $z=z_0$ and around the point at infinity $(z_\infty, \bar{z}_\infty)$ where the CLD action $\Gamma[\gamma_0]$ diverges. The bulk region is thus the UHP minus the disc $|z-z_0|<\epsilon$ and minus $|z|>1/\delta_\infty$. Its boundary has three pieces as shown in Fig.~\ref{fig:discreg}. We can write the CLD kinetic term $\Gamma_{\text{kinetic}}$ as integral around these boundaries: 
\begin{equation}
    \Gamma_{\text{kinetic}} = \frac{q}{4\pi}\int_\Sigma d^2z \, 2\partial\varphi \bar{\partial} \varphi=\frac{q}{4\pi}\int_{\partial\Sigma} \dd s\, \varphi\,\partial_n\varphi\, .
\end{equation}
The curvature term of the CLD action is evaluated with the flat caps of \cite{Komatsu-Maity2}, a cap of total curvature $-4\pi$ closing off the puncture at $z_0$, and a cap of $+8\pi$ closing off infinity, of which the UHP keeps one half, $+4\pi$. Thus we can write the curvature term as
\begin{equation}
    \Gamma_{\text{curv}}=\frac{q}{2\pi} \cdot(-4\pi)\cdot \varphi|_{z_0}+ \frac{q}{2\pi}\cdot(+4\pi)\cdot\varphi|_\infty = -2q\, (\varphi|_{z_0}-\varphi|_\infty ) \, .
\end{equation}
Note that we don't have any geodesic curvature along the real axis, $\hat{k}=0$, and the corresponding term drops out. Since $\varphi$ in \eqref{eq:phidisc} is symmetric under $z\to\bar z$, so $\partial_n\varphi=0$ on the real axis\footnote{Under a conformal map $z\to u$, the composite dilaton shifts as $\varphi_u=\varphi_z+\log|\dd z/\dd u|^2$, and for the map from the UHP to the unit disc the shift has normal derivative $-2$ on the boundary. Thus $\partial_n\varphi=0$ on the UHP is the frame-independent statement \eqref{eq:D1bc}, $ \partial_n\varphi+2\hat{k}=0$ on $\partial\Sigma$.}. Thus there is no contribution to $\Gamma$ from the real axis. 

On the circumference of the excised disc $|z-z_0|=\epsilon$, one has $|z-\bar z_0|\simeq2y_0$, so the dilaton is $\varphi\simeq\log(4w^2y_0^2)-\log\epsilon^2-\log(2y_0)^2=2\log(w/\epsilon)$. The outward normal points into the small disc, $\partial_n=-\partial_r$, and thus $\varphi\simeq-2\log r+{\rm const}$ implies $\partial_n\varphi=2/\epsilon$. Hence the contribution from the boundary of excised disc at $z_0$ to the CLD action reads
\begin{equation}
 \Gamma_{\rm kin}\big|_{z_0}=\frac{q}{4\pi}\cdot 2\pi\epsilon\cdot 2\log\frac w\epsilon\cdot\frac2\epsilon=2q\log\frac w\epsilon\, , \quad \text{and}\quad \Gamma_{\rm curv}\big|_{z_0}=-4q\log\frac w\epsilon\,,
 \label{eq:Gz0}
\end{equation}

Near the region at $\infty$, $|z|=1/\delta_\infty$ and the CLD field behaves as $\varphi\simeq\log(4w^2y_0^2)-2\log|z|^2=2\log(2wy_0)+4\log\delta_\infty$. The outward normal is radial, $\partial_n=\partial_r$ where $\varphi\simeq-4\log r$. This implies $\partial_n\varphi=-4\delta_\infty$. Thus the contribution from semi-circular boundary of length $\pi/\delta_\infty$ near the infinity reads,
\begin{align}
 \Gamma_{\rm kin}\big|_\infty=-2q\log(2wy_0)-4q\log\delta_\infty\, ,\quad \text{and}\quad
 \Gamma_{\rm curv}\big|_\infty&=4q\log(2wy_0)+8q\log\delta_\infty\,,
 \label{eq:Ginf}
\end{align}
Adding up, the $\log w$ from the insertion cancels against the $\log w$ from infinity in each line, and the regularized CLD action localized at the saddle map \eqref{eq:splus} reads,
\begin{equation}
 \ee^{-\Gamma_{\CLD}[\gamma_0]}=(2y_0)^{-2q}\,\delta_\infty^{-4q}\,\epsilon^{-2q}\,.
 \label{eq:Gammadiscresult}
\end{equation}
The dependence on two cutoffs $\epsilon$ and $\delta_\infty$ can be removed in the similar way as on the sphere \cite{Komatsu-Maity2}. We can substract the on-shell CLD action in the absence of vertex operator insertions, $\Gamma_0$ which removes the dependence $\delta_\infty^{-4q}$. On the other hand, $\epsilon^{-2q}$ can be absorbed in the renormalization of the winding vertex operator in \eqref{eq:Vw}. Thus the renormalized on-shell CLD action at the saddle map \eqref{eq:splus} reads
\begin{equation}
 \ee^{-\Gamma_{\rm ren}}=(2y_0)^{-2q}\, .
 \label{eq:Gammaren}
\end{equation}
This precisely provides the position dependence of the one-point function of a primary operator of weight $(q,q)$ on the UHP. This also confirms that our vertex
operators in \eqref{eq:Vw} is a conformal primary with dimension $(1, 1)$ since $q=1$.

\paragraph{Wilson line on the saddle.}
At the saddle, the string boundary wraps the spatial circle $w$ times at
fixed Euclidean time $X^0_E=\tau$. Its coupling to the gauge potential
\eqref{eq:appF} therefore gives
\begin{equation}
 \left.\exp\!\left(i\oint_C\mathcal A\right)\right|_{\gamma_0}
 = e^{iw\theta(\tau)}\,,
 \qquad
 \theta(\tau)=\theta_0+\frac{2\pi m}{L_E}\,\tau\,.
\end{equation}
As $\tau$ traverses the Euclidean time circle, the spatial holonomy
$e^{i\theta(\tau)}$ winds $m$ times. In the Yang--Mills description this
holonomy is a single eigenvalue of $U(\tau)$, and the phase
$e^{iw\theta(\tau)}$ is its contribution to $\operatorname{tr}U(\tau)^w$.

\paragraph{Disc one-point function.}

Keeping the Euclidean time zero mode $\tau=\operatorname{Im}c_0$
fixed and factoring out the propagator $e^{E\tau}$, we obtain at $q=1$,
\begin{equation}\label{final_one-point}
 e^{-E\tau}\big\langle V_w(z_0)\big\rangle_{\mathrm{D1},\theta}
 = \frac{C(w,\kappa)\,e^{iw\theta(\tau)}}
        {(2\,\operatorname{Im}z_0)^2}\, .
\end{equation}
The renormalized composite dilaton on the saddle supplies the factor $(2\,\operatorname{Im}z_0)^{-2}$. The Wilson line along its straight boundary gives $e^{iw\theta(\tau)}$, precisely the phase with which a single holonomy eigenvalue contributes to $\operatorname{tr}\,[U(\tau)^w]$. The coefficient $C(w,\kappa)$ contains the integral over the nonzero boundary modes and the overall disc normalization. We leave its evaluation, and the comparison with the corresponding Yang--Mills matrix element in the normalization fixed by the sphere two-point function, to future work\footnote{In two-dimensional Yang--Mills, the winding eigenvalue contributes $e^{iw\theta(\tau)}$ to $\operatorname{tr}\,[U(\tau)^w]$ with unit weight, for every winding $w$ and every flux $m$, up to corrections suppressed
by $1/N_c$. The normalization of $V_w$ is fixed on the sphere~\cite{Komatsu-Maity2}, where it cannot depend on the flux. A first-principles evaluation of $C(w,\kappa)$ would therefore leave no freedom in this comparison, and would test the proposal beyond the phase, through the dependence on both $w$ and $m$ of the amplitude for the brane to emit a winding string.}.

\section{Concluding remarks} \label{sec:conclusion}

We have proposed that a Euclidean D1-brane wrapping the target torus carrying $m$ units of worldvolume flux in the string theory dual descriptions of refs.~\cite{Komatsu-Maity1,Komatsu-Maity2} realises the two-dimensional Yang--Mills instanton in which a single eigenvalue of the spatial holonomy winds $m$ times. Two disc computations support this identification. For the disc partition function, we regulate the image size in target space and absorb the divergences into the brane tension and the $\theta$-angle. Removing the cutoff leaves a finite quadratic flux term of the Maxwell form~\eqref{action_eigenvalue_instanton}, up to the overall disc normalization, while all higher-order Born--Infeld corrections vanish. This holds precisely when the conformal anomaly of the worldsheet theory cancels; otherwise the quadratic term would itself vanish or diverge with the cutoff (see footnote~\ref{footnote_3}). For the disc one-point function of a winding-$w$ vertex, the straight boundary curve at fixed Euclidean time is a stable saddle. On this saddle, the composite dilaton reproduces the position dependence of a primary of weights $(1,1)$, and the Wilson line supplies the phase $e^{iw\theta(\tau)}$ with which a single eigenvalue contributes to $\operatorname{tr}U^w$, as in~\eqref{final_one-point}.

Two normalizations remain to be fixed. Computing the disc normalization $c_D$ in~\eqref{eq:c_D} requires accounting for the regularized volume of the disc conformal Killing group~\cite{EberhardtPal2021} and integrating over the shapes of the disc image with the target-space cutoff in place. This integral also includes the branched maps discussed in appendix~\ref{folded_maps}. The coefficient $C(w,\kappa)$ of the disc one-point function~\eqref{final_one-point} encodes fluctuations of the boundary curve. A first-principles determination of $c_D$ and $C(w,\kappa)$, along the lines of the D-instanton calculation of~\cite{Sen21}, would allow a finer quantitative comparison with the Yang--Mills predictions for the instanton action and the winding-state matrix element, respectively.

In addition to the flux sectors, chiral Yang--Mills theory on the torus exhibits a \emph{real instanton} sector with leading exponential weight, $\exp[-N_c\lambda A/8]$~\cite{ChenGuWang2026}. This sector is visible in the large-order behaviour of the genus expansion of the free energy. Previous analyses~\cite{LelliMaggioreRissone2003,OkuyamaSakai2018,ChenGuWang2026} suggest that the real instanton likewise originates from a single eigenvalue and may be dual to a brane closely related to the wrapped D1-brane studied here. Identifying the corresponding worldsheet boundary condition to reproduce the real instanton action remain an open problem. It is suggestive in this respect that the flux-independent term of \eqref{eq:perfect-square} has the magnitude of the real instanton action, and that the flux enters \eqref{eq:perfect-square} through the shift
$\lambda A/2\to\lambda A/2+2\pi i m$, which leaves the coefficients of the genus expansion invariant.

Other string worldsheet descriptions of two-dimensional Yang--Mills theory may shed light on the instanton sectors. In the topological string on a local elliptic curve~\cite{Vafa04,AOSV04}, the gauge theory arises on a stack of $N_c$ D4-branes, whose worldvolume flux induces D2- and D0-brane charges. Corrections of order $e^{-N_c}$ that couple the two chiral sectors have been interpreted in terms of baby universes~\cite{DGOV05}, while the instantons governing the large-order behaviour of the genus expansion are expected to correspond to BPS bound states of D-branes~\cite{ChenGuWang2026}. The chiral expansion has also been claimed to follow from a topological string theory of holomorphic maps~\cite{CordesMooreRamgoolam1997} at zero 't Hooft coupling. For the full theory, a Polyakov-type formulation of the topological rigid string~\cite{Horava1996} represents Wilson loops by worldsheet boundaries at vanishing 't Hooft coupling~\cite{AharonyKunduSheaffer2026}. It would be illuminating to identify the counterparts of the wrapped D1-brane and the real instanton in these alternative formulations.

\paragraph{Acknowledgements.}
I thank Shota Komatsu for collaboration on related works. I am grateful to International Centre for Theoretical Sciences, Bengaluru, for its hospitality during the final stages of this project. I am supported by Simons Foundation grant no.~575326 through the Simons Collaboration on Confinement and QCD Strings. ChatGPT and Claude were used as research tools to assist with intermediate arguments and computations, and to refine the presentation.



\appendix

\section{Contribution from branched disc maps}\label{folded_maps}
In this appendix, we return to the branched maps set aside in the calculation of the disc partition function in section~\ref{Disc_partition_function}. At each simple zero of \(\gamma'\), the composite dilaton tends to \(-\infty\). Following the prescription for interaction points in~\cite{Komatsu-Maity2}, we excise a neighbourhood of each zero whose image is a target-space disc of radius \(r_c R\). For fixed shape, the range of sizes for which the excisions are disjoint and lie in the interior of the disc gives a renormalized contribution proportional to \(\kappa^2\) as \(r_c\to0\). These configurations can therefore shift the disc normalization \(c_D\) in \eqref{eq:c_D} without generating Born--Infeld corrections.

We consider a disc map $\gamma_t(u)=a_0+t f(u)$ with $t=|a_1|>0$.
Varying $t$ at fixed shape $f$ rescales the image of the disc. Now we suppose that
$f'$ has $N_Z$ distinct simple zeros $u_I$ in the interior of the disc, $|u|<1$ and is nonzero
on the boundary, $|u|=1$. Near $u_I$ the map takes the form
$\gamma_t(u)-\gamma_t(u_I)=\tfrac12 t f''(u_I)(u-u_I)^2+\cdots$.
Excising a target disc of radius $r_cR$ therefore gives a worldsheet
cutoff $\epsilon_I^2\simeq 2r_cR/(t|f''(u_I)|)$. We first take the excision contours to be
well separated from one another and from the boundary.

On the excision circle the composite dilaton is
$\varphi_I\simeq\log(2r_c t|f''(u_I)|/R)$. The outward normal of the
retained region points into the hole, so $\partial_n\varphi\simeq-2/\epsilon_I$.
The contribution of this circle to the kinetic boundary integral
$\frac{q}{4\pi}\oint\varphi\,\partial_n\varphi\,\mathrm{d}\ell$
is thus $\Gamma_I^{\mathrm{in}}\simeq-q\varphi_I$. Together the inner
contours give
\begin{equation}
 \prod_{I=1}^{N_Z} e^{-\Gamma_I^{\mathrm{in}}}
 \simeq \left(\frac{2r_c t}{R}\right)^{qN_Z}
          \prod_{I=1}^{N_Z}|f''(u_I)|^q .
 \label{eq:c12-inner-contours}
\end{equation}
The outer disc boundary also contributes to the CLD action. Since
$\nabla^2\log|u-u_I|^2=4\pi\delta^{(2)}(u-u_I)$, the normal derivative
on the unit circle obeys
$\oint_{\partial D}\partial_n\varphi\,\mathrm{d}\ell=4\pi N_Z$.
Under the scaling $t\mapsto b t$, the shift $\varphi\mapsto\varphi+2\log b$ therefore
adds $2qN_Z\log b$ to the outer kinetic boundary term. Combining it with
\eqref{eq:c12-inner-contours} gives the full kinetic weight at fixed shape,
\[
 e^{-\Gamma_{\mathrm{kin}}}=H_f(\eta),\quad\text{with}\quad
 H_f(\eta)=h_f\,\eta^{qN_Z}
 \quad \text{as} \quad \eta \to 0.
\]
Here $h_f$ is finite for a fixed shape with separated zeros and $\eta=r_cR/t$. 

To extract the quadratic term, we write the area of the image as $\pi t^2G[f]$. At $q=1$ the curvature weight scales as
$(R/t)^4$ (see eq.~\eqref{eq:discexplicit}), while the coefficient of $(\kappa R^2)^2$ in
$\exp[-\kappa t^2G[f]]$ is $\tfrac12 G[f]^2(t/R)^4$. These powers of $t$
cancel. With the size measure $R\,\mathrm{d}t/t^2$ and
$g_s^{-1}=2r_c/\boldsymbol{g_s}$, we consider the range, $c\,r_cR<t<t_0$, where
$t_0$ is fixed and $c$ is a fixed number large enough that the excisions
are disjoint and the area cutoff is satisfied. Up to factors independent
of $t$ and $r_c$, this range contributes to the disc partition function 
\begin{equation}
 r_cR\int_{c\,r_cR}^{t_0}\frac{\mathrm{d}t}{t^2}\,
       H_f\!\left(\frac{r_cR}{t}\right)
 =\int_{r_cR/t_0}^{1/c}\mathrm{d}\eta\,H_f(\eta)
 \ \xrightarrow{\,r_c\to0\,}\
 \int_0^{1/c}\mathrm{d}\eta\,H_f(\eta).
 \label{eq:c12-branched-size}
\end{equation}
For a single simple zero, for example, the last integral behaves as
$h_f/(2c^2)$ at large $c$. Thus the branch points suppress a disc of fixed target size, while discs whose size shrinks with $r_cR$ can give a finite contribution to the Maxwell term.

We now ask whether the same shrinking discs can generate a Born--Infeld
correction. Let $K=\kappa R^2$. At $q=1$ the size measure, curvature
weight and factor $1/g_s$ together give $r_c R^5\,\mathrm{d}t/t^6$,
up to factors independent of $t$, $r_c$ and $\kappa$. On the range
$t\geq c\,r_cR$ of disjoint excisions, the fixed-shape integral in \eqref{fixed_shape_integral} is
therefore proportional to
\[
 I_f(K;r_c)=\frac{1}{r_c^4}\int_0^{1/c}\mathrm{d}\eta\,
       \eta^4 H_f(\eta)e^{-z},\qquad
 z=\frac{K G[f]\,r_c^2}{\eta^2}.
\]
On a shell with $t$ of order $r_cR$, the term of order $K^p$ scales as
$r_c^{2p-4}$. In particular, the quartic term on this shell is suppressed
by $r_c^4$. To include larger discs, for which this expansion is
nonuniform, we keep the exponential and subtract its constant and linear
terms. These are the terms removed by the local counterterms. The
remaining size integral is
\[
 (K G[f])^2\int_0^{1/c}\mathrm{d}\eta\,H_f(\eta)\,B(z),
 \qquad
 B(z)=\frac{e^{-z}-1+z}{z^2}
     =\int_0^1(1-v)e^{-vz}\,\mathrm{d}v .
\]
On the physical contour $\operatorname{Re}\kappa>0$, so
$|B(z)|\leq\tfrac12$. For each $\eta>0$, $B(z)\to\tfrac12$ as
$r_c\to0$. Since $H_f$ is integrable on this interval, dominated
convergence gives the limit
\[
 \frac{(K G[f])^2}{2}\int_0^{1/c}\mathrm{d}\eta\,H_f(\eta).
\]
The cutoff limit is quadratic in $\kappa$ even after including the
large-disc tail, so any non-analytic remainder in $\kappa$ vanishes.
Since $\kappa=\kappa_\lambda+2\pi^2\mathrm{i}m/A$, these branched
maps can shift the Maxwell coefficient $c_D$. The quartic flux term,
the first Born--Infeld correction, and all higher powers of $m$ vanish
as the cutoff is removed at fixed physical flux.

For the full disc partition function, the area cutoff
$t\sqrt{G[f]}\geq r_cR$ allows $\eta$ up to $\sqrt{G[f]}$.
This includes configurations in which excisions meet each other or the
disc boundary. For a prescription that preserves the above size scaling
there, the same argument extends to the full disc if the Maxwell weight
$G[f]^2 H_f(\eta)$ has a regulator-independent integrable bound with
respect to $\mathrm{d}\eta$ and the full shape measure, including the
sum over $N_Z$. The bound on $B(z)$ then permits the cutoff limit to be
taken under both integrals. Establishing this control near degenerate
shapes would exclude a finite Born--Infeld correction from the full
branched sector. Its contribution to $c_D$ would still have to be
evaluated. Thus determining the full coefficient $c_D$ requires, in addition to \eqref{eq:c_D}, integrating over branched shapes, including the regions where branch points approach one another or the disc boundary.

\bibliographystyle{klebphys2}
\bibliography{refs}

\end{document}